\documentclass[lettersize,journal]{IEEEtran}
\usepackage{amsmath,amsfonts}
\usepackage{algorithmic}
\usepackage{algorithm}
\usepackage{array}
\usepackage[caption=false,font=normalsize,labelfont=sf,textfont=sf]{subfig}
\usepackage{textcomp}
\usepackage{stfloats}
\usepackage{url}
\usepackage{verbatim}
\usepackage{graphicx}
\usepackage{cite}
\usepackage{enumitem}
\usepackage{amsmath,amssymb,amsthm,mathtools}
\usepackage{booktabs,tabularx}
\theoremstyle{plain}
\newtheorem{theorem}{Theorem}
\newtheorem*{theorem*}{Theorem~\ref{thm:main}}
\newtheorem*{theorem**}{Theorem~\ref{thm:dyadic}}
\newtheorem{lemma}[theorem]{Lemma}
\newtheorem{proposition}[theorem]{Proposition}
\newtheorem{corollary}[theorem]{Corollary}
\theoremstyle{definition}
\newtheorem{definition}{Definition}
\newtheorem{remark}{Remark}
\newtheorem*{remark*}{Remark}
\newtheorem{example}{Example}
\usepackage{xcolor} 
\newif\ifshowchanges
\showchangestrue

\usepackage{hyperref}
\newcommand{\F}{\mathbb{F}_2}
\newcommand{\CC}{\mathbb{C}}
\newcommand{\RR}{\mathbb{R}}
\newcommand{\ZZ}{\mathbb{Z}}
\newcommand{\Q}{\mathcal{Q}}
\newcommand{\Qj}{\mathcal{Q}^{(j)}}
\newcommand{\hQ}{\widehat{\mathcal{Q}}}

\newcommand{\CSS}[2]{(#1,#2)_{\mathrm{CSS}}}
\newcommand{\ket}[1]{\lvert #1\rangle}
\newcommand{\bra}[1]{\langle #1\rvert}
\newcommand{\proj}[1]{\lvert #1\rangle\langle #1\rvert}
\newcommand{\ind}[1]{\mathbf{1}\{#1\}}
\newcommand{\expi}[1]{\exp\{\iota #1\}}
\newcommand{\wH}{w_H}
\newcommand{\RZ}{R_Z}
\newcommand{\RX}{R_X}
\DeclareMathOperator{\punc}{punc}
\DeclareMathOperator{\short}{short}
\DeclareMathOperator{\Supp}{Supp}
\DeclareMathOperator{\Tr}{Tr}
\DeclareMathOperator{\diag}{diag}

\DeclareMathOperator{\spn}{span}
 
\ExplSyntaxOn
\seq_new:N \g__co_old_seq   
\seq_new:N \g__co_new_seq   
\cs_new_protected:Npn \__co_add:Nn #1#2
  { \clist_map_inline:nn {#2} { \seq_if_in:NnF #1 {##1} { \seq_gput_right:Nn #1 {##1} } } }
\cs_gset_protected:Npn  #1 { \__co_add:Nn \g__co_old_seq {#1} }
\cs_new_protected:Npn \__co_switch:
  { \cs_gset_protected:Npn \citation ##1 { \__co_add:Nn \g__co_new_seq {##1} } }
\AddToHook{enddocument}{ \__co_switch: }
\AddToHook{enddocument/afteraux}   
  {
    \str_if_eq:eeF { \seq_use:Nn \g__co_old_seq {,} } { \seq_use:Nn \g__co_new_seq {,} }
      { \use:c { @tempswatrue } }
  }
\cs_set_eq:NN \__co_begin:n \thebibliography
\cs_set_eq:NN \__co_end: \endthebibliography
\prop_new:N \l__co_prop
\seq_new:N \l__co_seq
\tl_new:N \l__co_tl
\cs_generate_variant:Nn \prop_put:Nnn { Nee }
\cs_new_protected:Npn \__co_emit:n #1
  {
    \prop_pop:NnNT \l__co_prop {#1} \l_tmpa_tl
      { \tl_put_right:Nx \l__co_tl { \exp_not:N \bibitem {#1} \exp_not:V \l_tmpa_tl } }
  }
\cs_generate_variant:Nn \__co_emit:n { e }
\RenewDocumentEnvironment {thebibliography} { m +b }
  {
    \seq_set_split:Nnn \l__co_seq { \bibitem } {#2}
    \seq_pop_left:NN \l__co_seq \l__co_tl            
    \prop_clear:N \l__co_prop
    \seq_map_inline:Nn \l__co_seq
      { \prop_put:Nee \l__co_prop { \tl_head:n {##1} } { \tl_tail:n {##1} } }
    \seq_map_function:NN \g__co_old_seq \__co_emit:n                   
    \seq_map_inline:Nn \l__co_seq { \__co_emit:e { \tl_head:n {##1} } }  
    \__co_begin:n {#1} \l__co_tl \__co_end:
  }
  { }
\ExplSyntaxOff
 
\definecolor{forestgreen}{HTML}{228B22}

\begin{document}
\title{Physical $Z$-Rotations Suffice to Transversally Realize Logical Diagonal Gates in CSS Codes}
 
\author{K.~Sai~Mineesh~Reddy and Navin~Kashyap%
\thanks{The work of K. Sai Mineesh Reddy is supported by the TCS Research Fellowship. The work of Navin Kashyap is supported in part by the ANRF MATRICS grant ANRF/ARGM/2025/000814/MTR.}%
\thanks{The authors are with the Department of Electrical Communication Engineering, Indian Institute of Science, Bengaluru 560012, India (e-mail: mineeshk@iisc.ac.in; nkashyap@iisc.ac.in).}}
 
 
 
\maketitle
 
\begin{abstract}
    Many known constructions of Calderbank--Shor--Steane (CSS) codes realize logical diagonal gates via transversal physical gates---that is, tensor products of single-qubit unitaries. Such code constructions typically restrict the physical operators to be transversal $Z$-rotations, where each tensor factor is a single-qubit $Z$-rotation. We show that this restriction incurs no loss of generality. Specifically, let $\CSS{C_1}{C_2}$ be a CSS code of length $n$ with $C_2 \subseteq C_1$, and suppose a transversal physical gate $U = U_1 \otimes \cdots \otimes U_n$, with arbitrary single-qubit unitaries $U_i$, realizes a logical gate that is diagonal in the coset-state basis. We prove that the same logical diagonal gate can be realized on $\CSS{C_1}{C_2}$ by a transversal physical $Z$-rotation, which can be chosen to replace every factor $U_i$ that is neither diagonal nor anti-diagonal by the identity or the Pauli-$Z$ gate. When the $Z$-distance $d_Z$ of the code is at least $2$, we further construct a transversal physical $Z$-rotation that realizes the same logical gate using rotation angles that are integer multiples of $\pi/2^{k_1-2}$, where $k_1 = \dim(C_1)$. Thus, transversal physical dyadic $Z$-rotations suffice whenever $d_Z \ge 2$, even though a realizing transversal physical $Z$-rotation need not itself have dyadic angles. As a corollary, for CSS codes with $Z$-distance at least $2$, every logical diagonal gate realizable via a transversal physical gate is a product of logical single-qubit and multi-controlled $Z$-rotations with dyadic angles.
\end{abstract}
\begin{IEEEkeywords}
CSS codes, fault-tolerant quantum computation, logical diagonal gates, puncturing and shortening, transversal gates, $Z$-rotations.
\end{IEEEkeywords}
 
\section{Introduction}\label{sec:intro}
A central challenge in fault-tolerant quantum computing is to process encoded quantum information without spreading errors across physical qubits. A quantum code $\Q$ with parameters $[[n,k,d]]$ encodes $k$ logical qubits into $n$ physical qubits and corrects Pauli errors of weight up to $\lfloor\frac{d-1}{2}\rfloor$~\cite{Sho95,CS96,Ste96a,Ste96b,KL97,Got97,CRSS98}. A logical operator is a unitary on the $n$ physical qubits that preserves the code space $\Q$, thereby executing a logical gate on the $k$ encoded qubits. Because physical gates are inherently noisy, logical operators must be implemented fault-tolerantly~\cite{Sho96,Got98,Got10}. Together with error correction, such fault-tolerant implementations underlie the threshold theorem, which guarantees that long quantum computations can be performed reliably whenever the physical error rate lies below a constant threshold~\cite{AB08,KLZ98,Kit97,AGP06}.
 
The simplest way to achieve fault tolerance is through transversal physical gates. In its general form~\cite[Ch.~5]{Got97}, transversality applies to logical operators acting on one or more code blocks: a physical unitary is transversal if it is a tensor product of unitaries, each acting on at most one physical qubit of each code block, so that it never couples two physical qubits within the same block~\cite{Got98,Got10}. A fault in a single tensor factor then affects at most one physical qubit per block, preventing error propagation within each block so that errors can be corrected independently by each underlying code block. Weaker notions of transversality also exist, such as fold-transversal gates that allow qubit permutations~\cite{Mou16,BB24} and constant-depth circuits~\cite{BK13}. In this paper, as in~\cite{RK26b}, we focus on the strongest form of transversality on a single code block: a tensor product $U = U_1 \otimes \cdots \otimes U_n$ of single-qubit unitaries, where $U_i$ acts on physical qubit~$i$.
 
By the Eastin--Knill theorem~\cite{EK09}, even under the general notion of transversality, no quantum code capable of detecting single-qubit errors can realize a universal set of logical gates via transversal physical gates. In particular, this limitation applies to the single-block setting considered here, where transversal gates are tensor products of single-qubit unitaries. Quantum gates are commonly divided into Clifford and non-Clifford gates. Supplementing the Clifford group with any single non-Clifford gate yields a universal gate set~\cite{NRS01}. On the other hand, circuits composed solely of Clifford gates can be simulated efficiently on a classical computer~\cite{Got98H,AG04,NC10}; non-Clifford gates are therefore essential for quantum advantage. In practice, the supplementary non-Clifford gate is typically chosen to be diagonal, such as $T = \RZ(\frac{\pi}{4})$~\cite{BMPRV00} or the controlled-controlled-$Z$ ($\text{CCZ}$) gate~\cite{CTV17}. Diagonal gates also play a central role in quantum algorithms, including the controlled phase rotations of the quantum Fourier transform in Shor's algorithm~\cite{Sho97} and the multi-controlled $Z$-rotations in Grover's algorithm~\cite{Gro96,NC10}. Consequently, quantum codes that realize logical diagonal gates via transversal physical gates are of central interest, and most constructions implement them using transversal physical $Z$-rotations, i.e., tensor products of single-qubit $Z$-rotations~\cite{KLZ96,BK05,BMD06,BMD07,BH12,LC13,Bom15,KB15,BC15,JBH16,CH17,Haa18,HH18,HaHa18,RCNP20a,RCNP20b,NH22,HLC22a,HLC22b,VB22,KBK22,WQB23,ABD+23,CLMRSS24,BCR24,CLMM24,SPW24,JA25,HLC25,BDEJS25,PCR25,Bro25,CB25,KT25,ZWHZ25,RK26a,BHMR26,BMLRB26,Wil26,BCHK26,JNPRS26,WJS26,LB26}.
 
In our earlier work~\cite{RK26b}, we characterized the nested pairs of binary linear codes $C_2 \subseteq C_1$ whose associated Calderbank--Shor--Steane (CSS) codes $\CSS{C_1}{C_2}$ realize a target logical diagonal gate via transversal physical dyadic $Z$-rotations---that is, tensor products of single-qubit $Z$-rotations whose angles are integer multiples of $\pi/2^p$ for some non-negative integer~$p$. From this line of study, two questions arise naturally. First, can a transversal physical gate with non-diagonal tensor factors realize a logical diagonal gate that no transversal physical $Z$-rotation realizes on the same code? Second, can a transversal physical $Z$-rotation with non-dyadic angles realize a logical diagonal gate that no transversal physical dyadic $Z$-rotation realizes on the same code? In this paper, we answer both questions in the negative for CSS codes---the first unconditionally, and the second under the assumption that every single-qubit $Z$ error is detectable, i.e., that the $Z$-distance of the code is at least~$2$.
 
\subsection{Literature Review}
\subsubsection{Limitations of Transversal Gates}
While transversal physical gates are fault-tolerant by construction because they strictly limit error propagation, they are constrained by fundamental no-go theorems. Foremost among these is the Eastin--Knill theorem~\cite{EK09} recalled above. For stabilizer codes, Zeng, Cross, and Chuang~\cite{ZCC11} had already proved this impossibility in a 2007 preprint, and Chen et al.~\cite{CCCZC08} extended it to subsystem stabilizer codes.
 
To organize the gates relevant to fault-tolerant computation, Gottesman and Chuang~\cite{GC99} introduced the Clifford hierarchy; its diagonal gates were characterized by Cui, Gottesman, and Krishna~\cite{CGK17}, with further structural properties established in~\cite{ZCC08,RCP19,And24}. Several works sharpen these no-go theorems by bounding the level of this hierarchy reachable by transversal physical gates or constant-depth circuits. Bravyi and K\"onig~\cite{BK13} showed that for topological stabilizer codes in $D$ spatial dimensions, every logical gate implementable by a constant-depth local physical circuit lies in the $D$-th level of the hierarchy. For general error-detecting stabilizer codes, Jochym-O'Connor, Kubica, and Yoder~\cite{JOKY18} proved that all transversally realizable logical gates are confined to a finite level of the Clifford hierarchy. Burton and Browne~\cite{BB22} showed that a family of hypergraph product codes admits no transversally realizable non-Clifford logical gates, and Fu et al.~\cite{FZLL25} extended this to hypergraph product codes of any dimension. Closest to our setting, Anderson and Jochym-O'Connor~\cite{AJO16} studied the transversal physical diagonal gates that can implement single- or two-qubit logical gates on qubit stabilizer codes; we revisit their statement on the angles of transversal $Z$-rotations in Section~\ref{sec:results}.
 
To achieve universal fault-tolerant quantum computation despite these no-go theorems, additional ingredients are required. Well-established techniques include magic state distillation~\cite{GC99,BK05,Rei05,BH12,MEK13,Jon13,CH17,HH18,HaHa18,KT19,Lit19,WHY25}, code switching and gauge fixing~\cite{PR13,ADP14,Bom15,KB15,Bom16,BKS21}, and code concatenation~\cite{JOL14,CJOL16,YTC16}; see~\cite{CTV17} for a review. More recently, Dua et al.~\cite{AAMV2026} realized a universal set of logical gates on a single CSS code using depth-one circuits of few-qubit gates interleaved with error correction, without magic state distillation or code switching.
 
\subsubsection{Logical Diagonal Gates in CSS Codes}
Several works characterize stabilizer codes, and in particular CSS codes, that realize logical diagonal gates via transversal physical gates. Hu, Liang, and Calderbank~\cite{HLC22a} derived necessary and sufficient conditions for a physical diagonal gate to preserve a stabilizer code; for CSS codes and transversal physical dyadic $Z$-rotations, these reduce to weight-divisibility conditions on the two classical codes, with further characterizations and constructions in~\cite{HLC22b,HLC25}. Camps-Moreno et al.~\cite{CLMRS26} determined the logical gates realized by transversal physical $Z$-rotations on a CSS code, while Webster, Quintavalle, and Bartlett~\cite{WQB23} and Bauer~\cite{Bau26} gave algorithms to find such gates. Using the homology of the chain complex associated with a CSS code, Haruna~\cite{Har26} classified the logical gates realized by transversal physical $Z$-rotations, and Ehara and Haruna~\cite{EH26a} gave an analogous classification for general physical diagonal gates. In~\cite{RK26b}, we characterized the CSS codes that realize a target logical diagonal gate via transversal physical dyadic $Z$-rotations. Building on this, we developed an appending framework that extends a given CSS code so that transversal physical $Z$-rotations realize prescribed addressable logical single-qubit and multi-controlled $Z$-rotations with dyadic angles within a single code block, though the resulting codes need not be low-density parity-check (LDPC).
 
Many code families realize logical diagonal gates via transversal physical $Z$-rotations, notably quantum Reed--Muller and Coxeter codes~\cite{KLZ96,BK05,LC13,BCHK26,CB25}, along with color codes and their generalizations~\cite{BMD06,BMD07,Bom15,KB15,KYP15,BC15,JBH16,VB22,SPW24}. Further examples include triorthogonal and divisible codes~\cite{BH12,HH18,NH22,BMLRB26,WJS26,Haa18,HLC22b} (widely used in magic state distillation), high-distance codes of short blocklength realizing logical $T$ gates~\cite{JA25}, and codes implementing logical controlled-$S$ and $\text{CCZ}$ gates within a single code block~\cite{Bro25,LB26}. Another prominent class is CSS-T codes~\cite{RCNP20a,RCNP20b,ABD+23,CLMRSS24,BCR24,CLMM24,BDEJS25,PCR25,BHMR26,JNPRS26,RK26a,Wil26}, i.e., CSS codes in which the transversal physical $T$ gate is a logical operator; depending on the code, the induced logical gate may be the logical identity~\cite{BDEJS25}, a Clifford gate~\cite{RK26a}, or a non-Clifford gate~\cite{BDEJS25,RK26a,Wil26,San26,LWC26,Mei26}. Beyond single-block constructions, three-dimensional surface codes~\cite{VB19} and the four-dimensional toric code~\cite{JOY21} realize logical $\text{CCZ}$ and $\text{CCCZ}$ gates, respectively, via transversal physical gates across code blocks. Asymptotically good codes with transversally realizable logical non-Clifford gates were first constructed over qudits~\cite{WHY25} and qubits~\cite{GG25,Ngu25}. Moreover, San-Jos\'e~\cite{San26} constructed the first asymptotically good qubit CSS codes realizing logical non-Clifford single-qubit $Z$-rotations via transversal physical $Z$-rotations; concurrent constructions appeared in~\cite{LWC26,Mei26}. Because those asymptotically good families are not LDPC, recent works have explored implementing logical non-Clifford gates---especially multi-controlled $Z$-rotations---on quantum LDPC codes via transversal or constant-depth circuits~\cite{SPW24,ZSPCB25,BDET26,Lin24,GL25,THLGH25,ET26,TB26,GG25b,LLLN25,LLL26,LLHL26,GTZ26,LWHL26}. In particular, asymptotically good quantum LDPC families realizing logical non-Clifford gates transversally were constructed in~\cite{LLHL26}, whereas, to the best of our knowledge, constructing such families that realize logical non-Clifford single-qubit $Z$-rotations transversally remains open.
 
Recent works also focus on realizing addressable logical gates, which act selectively on chosen logical qubits. Addressability is crucial for practical quantum algorithms, as they must target individual logical qubits or small subsets rather than act globally on all encoded qubits simultaneously. On CSS codes that do not split into codes on disjoint sets of physical qubits, no tensor product of single-qubit Clifford gates can implement a logical $H$, $HS$, $SH$, or $\text{CNOT}$ gate on a nonempty proper subset of the logical qubits~\cite{GJ26}. In contrast, for logical diagonal gates, asymptotically good CSS codes have been constructed on which transversal physical $Z$-rotations realize addressable logical $T$ gates~\cite{LWC26,Mei26} and, more generally, addressable logical single-qubit dyadic $Z$-rotations~\cite{Mei26}. Addressable logical $\text{CCZ}$ gates~\cite{HVWZ25a,HVWZ25b} and, more generally, multi-controlled-$Z$ gates~\cite{Gue25} have also been implemented on asymptotically good non-LDPC codes, and more recently on asymptotically good quantum LDPC codes~\cite{LLHL26}. However, these multi-qubit logical gates are transversal only across code blocks; within a single block, they rely on physical gates that couple qubits of the same block (as in~\cite{QWV23,HVWZ25a,HVWZ25b}).
 
\subsubsection{Non-Diagonal Physical Gates}
Most of the works above consider transversal physical $Z$-rotations. However, a transversal physical gate that realizes a logical diagonal gate need not have diagonal factors (Example~\ref{ex:old}). Kuehnke and Eisert~\cite[Corollary~10]{KE26} considered non-decomposable stabilizer codes of distance at least~$2$ that admit a non-Clifford transversal physical gate. They showed that, after a suitable local Clifford change of basis, every transversally realizable logical gate can also be implemented by a transversal physical gate that is diagonal up to Pauli-$X$ factors. Such a basis change, however, can take a CSS code out of CSS form. They further impose a full logical action condition, which requires every logical qubit to participate in some non-Pauli transversally realizable logical gate. Under this condition, any such stabilizer code admits a CSS counterpart that preserves the numbers of physical and logical qubits, does not decrease the distance, and retains every transversally realizable logical gate of the original code~\cite[Theorem~22 and Corollary~23]{KE26}. Hence, the search for stabilizer codes with transversally realizable logical non-Clifford gates can be restricted to CSS codes, to which they propose applying the criteria of~\cite{Har26,RK26b} for transversal physical $Z$-rotations. In contrast, for every CSS code, we show that each logical diagonal gate realized by an arbitrary transversal physical gate is also realized by a transversal physical $Z$-rotation on the same code, with no change of basis and no assumption on the distance.
 
Several works also investigate the group of logical gates realized by transversal physical $Z$-rotations and the rotation angles involved. For arbitrary qubit codes in which every single-qubit $Z$ error is detectable, He et al.~\cite{HZHZ26} showed that this group is finite and abelian and that each of its logical gates is realized by a transversal physical $Z$-rotation of finite order. Ehara and Haruna~\cite{EH26b} determined, for every quantum code, the group of logical gates realized by transversal physical gates diagonal in a fixed tensor-product basis and gave a tight lower bound on the total rotation angle of such a gate. Kuehnke and Eisert~\cite[Theorem~6]{KE26} considered stabilizer codes of distance at least~$2$. They showed that, after a suitable local Clifford change of basis, every transversally realizable logical gate can also be implemented by a transversal physical gate whose single-qubit factors are either Clifford gates or dyadic $Z$-rotations (up to phases and Pauli-$X$ factors). That result does not specify the dyadic angles explicitly. In contrast, for a CSS code $\CSS{C_1}{C_2}$ with $Z$-distance at least~$2$, we give the dyadic angles explicitly as integer multiples of $\pi/2^{\dim(C_1)-2}$, again with no change of basis.
 
\subsection{Our Main Contributions}
We now highlight the main contributions of this paper.
 
\subsubsection{Transversal Physical \texorpdfstring{$Z$}{Z}-Rotations Suffice}
Let $\CSS{C_1}{C_2}$ be an $[[n,k]]$ CSS code, whose coset states $\ket{y+C_2}$, for $y\in C_1/C_2$, form an orthonormal basis of the code space called the coset basis (Section~\ref{subsec:css}). Our first main result, Theorem~\ref{thm:main}, can be paraphrased as follows:
\begin{quote}
\itshape If a transversal physical gate $U=U_1\otimes\cdots\otimes U_n$, with arbitrary single-qubit unitaries $U_i$, realizes a logical gate that is diagonal in the coset basis of $\CSS{C_1}{C_2}$, then there exists a transversal physical $Z$-rotation realizing the same logical diagonal gate on the same code, up to a global phase.
\end{quote}
Consequently, for CSS codes, the logical diagonal gates realizable via arbitrary transversal physical gates coincide with those realizable via transversal physical $Z$-rotations, which were studied in~\cite{CLMRS26,RK26b}.
 
Theorem~\ref{thm:pauli} refines Theorem~\ref{thm:main} by specifying this transversal $Z$-rotation factor by factor: every factor $U_i$ of $U$ that is neither diagonal nor anti-diagonal, however generic, can be replaced by $I_2$ or $Z$, while every diagonal or anti-diagonal factor is retained up to multiplication by a Pauli operator. In particular, if no factor of $U$ is diagonal or anti-diagonal, then $U$ realizes a logical $Z$-type Pauli gate.

\subsubsection{Transversal Physical Dyadic \texorpdfstring{$Z$}{Z}-Rotations Suffice When \texorpdfstring{$d_Z\ge2$}{dZ >= 2}}
Let $k_1:=\dim(C_1)$. Our second main result, Theorem~\ref{thm:dyadic}, shows that if the $Z$-distance $d_Z$ is at least~$2$---that is, if every single-qubit $Z$ error is detectable---then for any logical diagonal gate realized via a transversal physical $Z$-rotation on $\CSS{C_1}{C_2}$, there is an explicit transversal physical dyadic $Z$-rotation, with angles in $\frac{\pi}{2^{k_1-2}}\ZZ$, that realizes the same logical diagonal gate on $\CSS{C_1}{C_2}$. Combined with Theorem~\ref{thm:main}, this yields Corollary~\ref{cor:dyadic}: on any CSS code with $d_Z\ge2$, every transversally realizable logical diagonal gate is realized by such a transversal physical dyadic $Z$-rotation. Thus, for such codes, the restriction to transversal physical dyadic $Z$-rotations in~\cite{RK26b} incurs no loss of generality. 
 
By~\cite[Remark~5]{RK26b} (see also~\cite{CLMRS26}), it follows that every such logical gate is a product of logical single-qubit and multi-controlled $Z$-rotations with dyadic angles, although these factors need not themselves be transversally realizable on the same code. Conversely, the appending framework of~\cite{RK26b} constructs CSS codes with $k\ge1$ and $d\ge3$ on which transversal physical $Z$-rotations realize any prescribed product of such rotations (Remark~\ref{rem:phases}). Therefore, a logical diagonal gate is transversally realizable on some CSS code with $d_Z\ge2$ if and only if it is such a product.
 
\subsection{Outline}
The remainder of the paper is organized as follows. Section~\ref{sec:notation} establishes the notation and preliminaries, and Section~\ref{sec:results} states our main results. Section~\ref{sec:factors} derives structural conditions on a CSS code that force a single-qubit factor of a transversal physical gate realizing a logical diagonal gate to be diagonal, anti-diagonal, or $X$-preserving. Section~\ref{sec:reduction} shows how to reduce the action of a transversal physical gate realizing a logical diagonal gate on a CSS code of length~$n+1$ to an analogous transversal physical gate action on a reduced CSS code of length~$n$. Section~\ref{sec:proof} combines this reduction with induction to prove Theorem~\ref{thm:main}, establishing that transversal physical $Z$-rotations suffice to realize any transversally realizable logical diagonal gate in CSS codes; in Theorem~\ref{thm:pauli}, we further provide the structure of the realizing transversal physical $Z$-rotation in terms of the original transversal physical unitary. In Section~\ref{sec:dyadic}, we prove Theorem~\ref{thm:dyadic} and Corollary~\ref{cor:dyadic}, which show that whenever the $Z$-distance is at least~$2$, transversal physical dyadic $Z$-rotations suffice to realize any transversally realizable logical diagonal gate. Section~\ref{sec:conclusion} concludes the paper with directions for future work. Appendices~\ref{app:stabstate} and~\ref{app:criterion} contain the proofs of Lemmas~\ref{lem:stabstate} and~\ref{lem:criterion}, respectively.

\section{Notation and Preliminaries}\label{sec:notation}
This section introduces the notation and background material used throughout the paper. 
 
\subsection{Binary Linear Codes}\label{subsec:Linear_codes}
Let $\F$ denote the binary field, and for a positive integer $n$, let $[n]:=\{1,2,\dots,n\}$. We write a vector $x \in \F^n$ as $x=(x(1),\dots,x(n))$. The standard basis of $\F^n$ is denoted by $\{e_i:i\in[n]\}$, where $e_i$ has a $1$ in its $i$-th coordinate and $0$ elsewhere. Let $\mathbf{0}_n$ denote the all-zeros vector of length $n$. We use $\oplus$ for binary vector addition and $+$ for integer or real addition. For $x \in \F^n$, its support and Hamming weight are defined as $\Supp(x) := \{ i \in [n] : x(i) \neq 0 \}$ and $\wH(x) := |\Supp(x)|$, respectively. For a binary, integer, or real vector $w=(w(1),\dots,w(n))$ and $x \in \F^n$, their dot product is $w \cdot x := \sum_{i=1}^n w(i) x(i)$, where elements of $\F$ are treated as the integers in the sum. The indicator $\ind{\mathcal{P}}$ is $1$ if the statement $\mathcal{P}$ holds and $0$ otherwise.
 
For any two vectors $x, y \in \F^n$, we write $x \preceq y$ if $\Supp(x) \subseteq \Supp(y)$, and $x \npreceq y$ otherwise (i.e., if $\Supp(x) \nsubseteq \Supp(y)$). Similarly, we write $x \precneqq y$ if $\Supp(x) \subsetneq \Supp(y)$ (i.e., $x \preceq y$ with $x \ne y$). For a binary linear code $A$, we denote its dimension by $\dim(A)$, its minimum distance by $d(A)$, and its dual by $A^\perp$. For two linear codes $A, B \subseteq \F^n$, their sum is defined as $A+B := \{a \oplus b: a \in A,\ b \in B\}$; when $A \cap B = \{\mathbf{0}_n\}$, their sum is direct and is denoted by $A \oplus B$. Furthermore, we write $\langle J\rangle$ for the $\F$-linear span of a set $J \subseteq \F^n$. A coordinate $i \in [n]$ is said to be identically zero in $A$ if $a(i)=0$ for all $a \in A$. A nonzero vector $a\in A$ is called a minimal vector of $A$ if no nonzero vector $b \in A$ satisfies $b \precneqq a$.
 
For a subset of coordinates $S \subseteq [n]$, let $x_S:=(x(i) : i \in S) \in \F^{|S|}$ denote the restriction of a vector $x \in \F^n$ to $S$ (maintaining the coordinate order), and let $A[S] := \{a \in A : \Supp(a) \subseteq S\}$ denote the subcode of $A$ consisting of all vectors supported within $S$. For a coordinate $j \in [n]$ and $S=[n]\setminus \{j\}$, puncturing and shortening~\cite{MS77} a code $A$ at the coordinate $j$ yield the codes
\begin{align*}
    \punc_j(A) &:= \{a_S : a \in A\}, \\
    \short_j(A) & := \{a_S :a \in A[S]\}.
\end{align*}
Equivalently, $\punc_j(A)$ is obtained by deleting coordinate $j$ from every vector in $A$, whereas $\short_j(A)$ retains only the vectors $a \in A$ with $a(j)=0$ and then deletes coordinate $j$.
 
\subsection{Pauli Operators, \texorpdfstring{$Z$}{Z}-Rotations, and Transversal Gates}\label{subsec:pauli}
This subsection reviews the notation introduced in \cite{RK26b}.
 
\subsubsection{Pauli Operators}
The single-qubit Pauli operators are
\begin{equation*}
    I_2:=\begin{bmatrix}1&0\\0&1\end{bmatrix},\
    X:=\begin{bmatrix}0&1\\1&0\end{bmatrix},\
    Z:=\begin{bmatrix}1&0\\0&-1\end{bmatrix},\
    Y:=\iota XZ,
\end{equation*}
where $\iota = \sqrt{-1}$. For $a, b\in\F^n$, the $n$-qubit Pauli operator is defined as $E(a,b) := \bigotimes_{i=1}^n \iota^{a(i)b(i)} X^{a(i)}Z^{b(i)}$. For brevity, we write $X(a) := E(a,\mathbf{0}_n) = X^{a(1)}\otimes\cdots\otimes X^{a(n)}$ and $Z(b):=E(\mathbf{0}_n,b)=Z^{b(1)}\otimes\cdots\otimes Z^{b(n)}$, so that $Z(b)X(a)=(-1)^{a \cdot b}X(a)Z(b)$. For each $j \in [n]$, $X_j:=X(e_j)$ and $Z_j:=Z(e_j)$ denote $X$ and $Z$ acting on qubit $j$ alone. We write $I_m$ for the $m \times m$ identity operator, and $H:=\frac{1}{\sqrt2}\left[\begin{smallmatrix}1&1\\1&-1\end{smallmatrix}\right]$ for the Hadamard gate.
 
\subsubsection{\texorpdfstring{$Z$}{Z}-Rotations}\label{subsubsec:z-rot}
The computational basis of $(\CC^2)^{\otimes n}$ is $\{\ket v:v\in\F^n\}$, and we define $\ket\pm:=(\ket0\pm\ket1)/\sqrt2$. When a physical qubit $j \in [n]$ is singled out in a basis state $\ket{v}$, we list it first and write $\ket{v}=\ket{v(j)}_j\otimes\ket{v_S}$, where $S = [n] \setminus \{j\}$; this simply reorders the tensor factors. For $c_1,\dots,c_m \in \CC$, let $\diag(c_1,\dots,c_m)$ denote the $m \times m$ diagonal matrix with diagonal entries $c_1,\dots,c_m$. Following~\cite{RK26b}, the single-qubit $Z$-rotation by angle $\theta \in \RR$ is defined as
\begin{equation*}
    \RZ(\theta):=\diag(1,\expi{\theta}).
\end{equation*}
We call $\RZ(\theta)$ a \emph{dyadic $Z$-rotation} if $\theta \in \frac{\pi}{2^p}\ZZ$ for some non-negative integer $p$, i.e., if $\expi{\theta}$ is a root of unity whose order is a power of~$2$. Analogously, we define the single-qubit $X$-rotation by $\RX(\theta):=H\RZ(\theta)H$. Finally, every diagonal single-qubit unitary is a $Z$-rotation up to a global phase: $\diag(\expi{\alpha},\expi{\beta})=\expi{\alpha}\RZ(\beta-\alpha)$ for $\alpha, \beta \in \RR$.
 
\subsubsection{Transversal Gates}
As mentioned in the introduction, we consider the strongest form of transversality, in which transversal gates are tensor products of single-qubit unitaries.
 
\begin{definition}[Transversal Gates]\label{def:transversal}
A \emph{transversal gate} on $n$ qubits is an operator $U=U_1\otimes\cdots\otimes U_n$, where $U_1,\dots,U_n$ are single-qubit unitaries, called the \emph{factors} of $U$. It is a \emph{transversal diagonal gate} if every factor is diagonal. For $\theta=(\theta(1),\dots,\theta(n))\in\RR^n$, the \emph{transversal $Z$-rotation} with angle vector $\theta$ is
\begin{align*}
    D_\theta & :=\RZ(\theta(1))\otimes\cdots\otimes\RZ(\theta(n)),\ \ \text{so that} \\
    &D_\theta\ket{v} =\expi{\theta\cdot v}\ket v\quad\text{for }v\in\F^n.
\end{align*}    
It is called a \emph{transversal dyadic $Z$-rotation} if $\theta(i) \in \frac{\pi}{2^{p_i}}\ZZ$ for some non-negative integer $p_i$ for each $i \in [n]$, and thus $\theta\in\frac{\pi}{2^p}\ZZ^n$ with $p=\max\{p_1, \ldots, p_n\}$.
\end{definition}
 
In the notation of \cite{RK26b}, a transversal physical dyadic $Z$-rotation $U(p,w)$, with $p\ge0$ and $w\in\ZZ^n$ having at least one odd entry, is given by $D_\theta$ with $\theta=\frac{\pi}{2^p}w$. For a transversal gate $U$ and a set of physical qubits $S\subseteq[n]$, we write $U_S:=\bigotimes_{i\in S}U_i$ for the resulting $|S|$-qubit unitary. When a single qubit $j \in [n]$ is singled out, we write $U=U_j\otimes U_S$, where $S=[n] \setminus \{j\}$. 
 
A single-qubit unitary $V$ is called \emph{$X$-preserving} if $VXV^\dagger = \pm X$, and \emph{$Z$-preserving} if $VZV^\dagger = \pm Z$. A straightforward calculation shows that a single-qubit unitary $V$ is diagonal if and only if $VZV^\dagger = Z$, and is \emph{anti-diagonal}---meaning $V = \left[\begin{smallmatrix}0&c\\d&0\end{smallmatrix}\right]$ for some $c,d \in \CC$---if and only if $VZV^\dagger = -Z$. Hence, $V$ is $Z$-preserving if and only if it is diagonal or anti-diagonal.
 
\subsection{CSS Codes and Coset States}\label{subsec:css}
Consider a nested pair of binary linear codes $C_2 \subseteq C_1 \subseteq \F^n$ with dimensions $k_2 := \dim(C_2)$ and $k_1 := \dim(C_1)$, and set $k := k_1 - k_2$. The CSS code $\CSS{C_1}{C_2}$ is defined as the joint $(+1)$-eigenspace of the $X$-type stabilizers $\{X(a) : a \in C_2\}$ and the $Z$-type stabilizers $\{Z(b) : b \in C_1^\perp\}$~\cite{CS96,Ste96a,Got97}:
\begin{multline*}
    \Q := \CSS{C_1}{C_2} = \bigl\{\psi \in (\CC^2)^{\otimes n} : X(a)\psi = Z(b)\psi = \psi \\
    \text{for all } a \in C_2,\, b \in C_1^\perp\bigr\}.
\end{multline*}
The operators $X(a)$ with $a \in C_1$ and $Z(b)$ with $b \in C_2^\perp$ act as logical $X$- and $Z$-operators, respectively; in particular, those with $a \in C_1 \setminus C_2$ and $b \in C_2^\perp \setminus C_1^\perp$ act nontrivially on the code space~$\Q$.
 
\subsubsection{Parameters}
The code $\Q$ has dimension $\dim_\CC(\Q) = 2^k$, encoding $k$ logical qubits into $n$ physical qubits; we call this an $[[n,k]]$ CSS code. When $k \ge 1$, its minimum distance is defined as $d := \min\{d_X, d_Z\}$, where the $X$- and $Z$-distances are given by
\begin{equation*}
    d_X := \min_{x \in C_1 \setminus C_2} \wH(x) \qquad\text{and}\qquad d_Z := \min_{z \in C_2^\perp \setminus C_1^\perp} \wH(z).
\end{equation*}
In this case, $\Q$ is referred to as an $[[n,k,d]]$ CSS code. 
 
\subsubsection{Coset States}
Since $C_2 \subseteq C_1 \subseteq \F^n$ are binary linear codes, the coset representatives of $C_2$ in $C_1$ can be chosen to form a $k$-dimensional linear code, which we denote by $C_1/C_2$.\footnote{This choice of coset representatives is not unique; as in~\cite{RK26a,RK26b}, it is arbitrary.} Each coset of $C_2$ in $C_1$ then has a unique representative in $C_1/C_2$, so that $C_1 = C_2 \oplus (C_1/C_2)$, and $\mathbf{0}_n$ represents $C_2$ itself. Note that $C_1/C_2$ denotes the coset space, and $C_1 \setminus C_2$ denotes the set difference.
 
For each $y \in C_1/C_2$, the corresponding \emph{coset state} is the normalized superposition over the coset $y+C_2$:
\begin{equation}\label{eq:coset}
  \ket{y+C_2} := \frac{1}{\sqrt{|C_2|}}\sum_{x \in C_2}\ket{y \oplus x}.
\end{equation}
Because the right-hand side of~\eqref{eq:coset} depends only on the coset $y+C_2$ and not on the representative $y$, requiring $C_1/C_2$ to be linear entails no loss of generality: every choice of representatives yields the same set of coset states. Accordingly, as in~\cite[Section~10.4.2]{NC10}, for any $u \in C_1$ we write $\ket{u+C_2}$ for the coset state corresponding to $u+C_2$; that is, $\ket{u+C_2} = \ket{y+C_2}$, where $y \in C_1/C_2$ is the unique representative of $u+C_2$. The representatives in $C_1/C_2$ themselves remain fixed. Distinct cosets are disjoint, so the $2^k$ coset states are orthonormal. Since they lie in $\Q$ and $\dim_\CC(\Q) = 2^k$, they form an orthonormal basis of~$\Q$. In particular,
\begin{equation*}
    \Q = \spn\{\ket{y+C_2} : y \in C_1/C_2\}.
\end{equation*}
 
The linear choice of $C_1/C_2$ also matches the CSS encoding in~\cite{RK26b}, where one fixes a basis $\{y_1, \dots, y_k\}$ of $C_1/C_2$ (each $y_i \in C_1 \setminus C_2$) and defines the logical basis states $\ket{a}_L := \frac{1}{\sqrt{|C_2|}}\sum_{x \in C_2}\ket{x \oplus y_a}$ for $a \in \F^k$, with $y_a := \bigoplus_{i=1}^k a(i)\,y_i$. Since $C_1/C_2$ is a $k$-dimensional linear code, the map $a \mapsto y_a$ is a bijection from $\F^k$ onto $C_1/C_2$. Hence, $\ket{a}_L = \ket{y_a + C_2}$ for every $a \in \F^k$, and the logical basis states of~\cite{RK26b} are precisely the coset states.
 
\subsection{Logical Diagonal Gates}\label{subsec:logical}
For unitaries $U$ and $U'$ and a quantum code $\Q$, we write $U \doteq U'$ on $\Q$ if there exists $\gamma \in \CC$ with $|\gamma|=1$ such that
$U \psi=\gamma U' \psi$ for all $\psi \in \Q$.
 
\begin{definition}[Realizing a Logical Diagonal Gate]\label{def:realize}
An $n$-qubit unitary $U$ \emph{realizes a logical diagonal gate} on $\Q=\CSS{C_1}{C_2}$ if it multiplies every coset state by a phase---that is, if there exist real numbers $\lambda_y$ ($y\in C_1/C_2$) such that
\begin{equation}\label{eq:hyp}
  U\ket{y+C_2}=\expi{\lambda_y}\ket{y+C_2}\qquad\text{for all }y\in C_1/C_2.
\end{equation}
In that case, $U$ preserves $\Q$ and realizes the logical gate
$U_L=\diag\bigl(\expi{\lambda_y}:y\in C_1/C_2\bigr)$, which is diagonal in the coset basis.
\end{definition}
 
Since the coset basis does not depend on the choice of coset representatives, whether $U$ satisfies~\eqref{eq:hyp} is independent of this choice. For each $y \in C_1/C_2$ and $u \in y+C_2$, we write $\lambda_u := \lambda_y$, so that $U\ket{u+C_2} = \expi{\lambda_u}\ket{u+C_2}$ for every $u \in C_1$. Throughout the paper, we treat any two logical gates that differ only by a global phase as the same, since a global phase has no physical effect; in particular, if $U$ realizes a logical diagonal gate on~$\Q$ and $D \doteq U$ on~$\Q$, then $D$ realizes the same logical gate.
 
\subsection{Reduced and Enlarged CSS Codes}\label{subsec:reduced}
In this subsection, we introduce the reduced and enlarged CSS codes obtained from a given CSS code, which play a central role in the proof of our main result (Theorem~\ref{thm:main}). Let $n \ge 1$, let $C_2\subseteq C_1\subseteq \F^{n+1}$ be binary linear codes with $k=\dim(C_1) -\dim(C_2)$, let $j\in[n+1]$ be a physical qubit, and set $S=[n+1]\setminus\{j\}$.
 
\begin{definition}[Reduced Codes]\label{def:reduced}
The \emph{reduced classical codes at $j$} are $C_1^{(j)}:=\punc_j(C_1)$ and $C_2^{(j)}:=\short_j(C_2)$, and the
\emph{reduced CSS code at $j$} is $\Qj:=\CSS{C_1^{(j)}}{C_2^{(j)}}$.
\end{definition}
 
Since $C_2^{(j)}=\short_j(C_2) \subseteq \short_j(C_1) \subseteq\punc_j(C_1)=C_1^{(j)}$, the reduced code $\Qj$ is a CSS code on the $n$ physical qubits in $S$.
 
\begin{definition}[Enlarged Codes]\label{def:enlarged}
The \emph{enlarged classical codes at $j$} are $\widehat C_1:=C_1+\langle e_j\rangle$ and $\widehat C_2:=C_2+\langle e_j\rangle$, and the corresponding \emph{enlarged CSS code at $j$} is $\hQ:=\CSS{\widehat C_1}{\widehat C_2}$.
\end{definition}
 
Observe that $C_2\subseteq\widehat C_2\subseteq\widehat C_1$ and $e_j \in \widehat C_2$. The term ``enlarged'' refers to the classical codes: the enlarged CSS code need not contain $\Q$, and if $e_j\in C_1\setminus C_2$, then $\widehat C_1=C_1$ and the enlarged CSS code encodes $k-1$ logical qubits.
 
This concludes the preliminaries and notation section; any additional notation will be introduced as needed.
 
\section{Main Results}\label{sec:results}
 
In this section, we state our main results, which are proved in the remainder of the paper. 
 
Our first main result shows that whenever a transversal physical gate realizes a logical diagonal gate on a CSS code, there exists a transversal physical $Z$-rotation realizing the same logical gate on the code. 
\begin{theorem}\label{thm:main}
Let $\Q=\CSS{C_1}{C_2}$ be an $[[n,k]]$ CSS code, and let $U=U_1\otimes\cdots\otimes U_n$ be a transversal physical unitary that realizes a logical diagonal gate on $\Q$. Then there exist diagonal single-qubit unitaries $D_1,\dots,D_n$ such that
\begin{equation*}
    (D_1\otimes\cdots\otimes D_n)\psi=U\psi\qquad\text{for all }\psi\in\Q.
\end{equation*}
Consequently, if $D_i=\expi{\alpha_i}\RZ(\theta(i))$ with $\alpha_i,\theta(i)\in\RR$ for $i\in[n]$, then the transversal physical $Z$-rotation $D_\theta$ satisfies $D_\theta\psi=\exp\{-\iota\sum_{i=1}^n\alpha_i\}\,U\psi$ for all $\psi\in\Q$; i.e., $D_\theta$ realizes the same logical gate as $U$.
\end{theorem}
 
\begin{remark*}
Conversely, any transversal physical $Z$-rotation that preserves $\Q$ realizes a logical diagonal gate on $\Q$ (see Lemma~\ref{lem:criterion}). Hence, for CSS codes, the logical gates that are diagonal in the coset basis and realizable via transversal physical unitaries are exactly those realizable via transversal physical $Z$-rotations.
\end{remark*}
 
The diagonal factors $D_1,\dots,D_n$ in Theorem~\ref{thm:main} can be chosen to be related to the corresponding factors of $U$.
 
\begin{theorem}\label{thm:pauli}
The diagonal single-qubit unitaries $D_1,\dots,D_n$ in Theorem~\ref{thm:main} can be chosen such that, for every $i\in[n]$ and up to a phase,
\begin{itemize}
  \item $D_i\in\{U_i,ZU_i\}$ if $U_i$ is diagonal, 
  \item $D_i\in\{U_iX,ZU_iX\}$ if $U_i$ is anti-diagonal, and
  \item $D_i\in\{I_2,Z\}$ if $U_i$ is neither diagonal nor anti-diagonal.
\end{itemize}
In particular, if no factor $U_i$ is diagonal or anti-diagonal, then there exists $g\in C_2^\perp$ such that $U\doteq Z(g)$ on $\Q$; that is, $U$ realizes the logical Pauli gate $\ket{y+C_2}\mapsto(-1)^{g\cdot y}\ket{y+C_2}$.
\end{theorem}
In words, every factor $U_i$ that is neither diagonal nor anti-diagonal can be replaced by $I_2$ or $Z$, whereas every diagonal or anti-diagonal factor is retained up to multiplication by a Pauli operator.
 
By Theorem~\ref{thm:main}, to realize logical diagonal gates on CSS codes, it suffices to consider transversal physical $Z$-rotations. It was stated in~\cite[Theorem~1]{AJO16} that, on a CSS code with $k\ge1$ and $d\ge2$, if the transversal physical $Z$-rotation $\RZ(\theta)^{\otimes n}$ implements a non-identity logical gate, then $\RZ(\theta)$ is a dyadic $Z$-rotation; in the notation $Z(\vartheta):=\diag(1,\expi{\pi\vartheta})$ of~\cite{AJO16}, $\RZ(\theta)=Z(\theta/\pi)$ must be of the form $Z(a/2^m)$ for integers $a$ and $m\ge0$. However, this statement does not hold in general. For example, on the $[[21,1,3]]$ CSS code obtained by encoding each qubit of the Steane code into the $3$-qubit bit-flip repetition code, the transversal physical $Z$-rotation $\RZ(\frac{\pi}{6})^{\otimes21}$, i.e., $Z(\frac{1}{6})^{\otimes21}$ in the notation of~\cite{AJO16}, realizes the non-identity logical phase gate $\diag(1,-\iota)$ (Example~\ref{ex:nondyadic}). Nevertheless, our second main result shows that, when $d_Z\ge2$, any transversal physical $Z$-rotation preserving the code space can be replaced by a transversal physical dyadic $Z$-rotation with the same action on the code space. Hence, for such codes, any logical diagonal gate realizable via a transversal gate is realized via a transversal physical dyadic $Z$-rotation.
 
\begin{theorem}\label{thm:dyadic}
Let $\Q=\CSS{C_1}{C_2}$ be a CSS code of length $n$ with $d_Z\ge2$, where $k_1=\dim(C_1)$, and let $D_\theta$ be a transversal physical $Z$-rotation that preserves $\Q$. Then there exists $\theta'\in\frac{\pi}{2^p}\ZZ^n$, where $p:=k_1-2$, such that $D_{\theta'}\psi=D_\theta\psi$ for all $\psi\in\Q$; that is, the transversal physical dyadic $Z$-rotation $D_{\theta'}$ realizes the same logical diagonal gate as $D_\theta$. If, moreover, we have $d(C_1^\perp) \ge 3$, then $\theta\in\frac{\pi}{2^p}\ZZ^n$; that is, $D_\theta$ is itself a transversal physical dyadic $Z$-rotation.
\end{theorem}
 
Combining Theorems~\ref{thm:main} and~\ref{thm:dyadic} yields the following corollary. 
 
\begin{corollary}\label{cor:dyadic}
Let $\Q=\CSS{C_1}{C_2}$ be a CSS code of length $n$ with $d_Z\ge2$, where $k_1=\dim(C_1)$. If a transversal physical gate realizes a logical diagonal gate $U_L$ on $\Q$, then there exists $\theta'\in\frac{\pi}{2^{k_1-2}}\ZZ^n$ such that the transversal physical dyadic $Z$-rotation $D_{\theta'}$ realizes $U_L$ on $\Q$.
\end{corollary}
 
The assumption $d_Z\ge2$ cannot be dropped in Theorem~\ref{thm:dyadic} or Corollary~\ref{cor:dyadic} (see Example~\ref{ex:rep}), and the dual distance condition cannot be dropped in the second statement of Theorem~\ref{thm:dyadic} (see Example~\ref{ex:nondyadic}).

\begin{remark}\label{rem:kzero} 
As $d_Z$ is defined only when $k\ge1$, Theorem~\ref{thm:dyadic} and Corollary~\ref{cor:dyadic} concern codes with $k\ge1$. If $k=0$, then $\Q$ is spanned by $\ket{\mathbf{0}_n+C_2}$. In this case, any $D_\theta$ that preserves $\Q$ fixes this state (see Lemma~\ref{lem:criterion}) and therefore acts as the identity on $\Q$; so the first statement of Theorem~\ref{thm:dyadic} holds with $\theta':=(0,\dots,0)$, i.e., $D_{\theta'}=I_{2^n}$. Likewise, Corollary~\ref{cor:dyadic} holds with $D_{\theta'}=I_{2^n}$ (see Proposition~\ref{prop:k0}).
\end{remark}

By~\cite[Remark~5]{RK26b} (see also~\cite{CLMRS26}), the logical gate realized by a transversal physical dyadic $Z$-rotation on a CSS code is a product of logical single-qubit and multi-controlled $Z$-rotations with dyadic angles. Hence, by Corollary~\ref{cor:dyadic}, when $d_Z \ge 2$, every logical diagonal gate realizable via a transversal gate is such a product (see Remark~\ref{rem:phases}).
 
We prove Theorem~\ref{thm:main} and Theorem~\ref{thm:pauli} together in Section~\ref{sec:proof}, by induction on the number of physical qubits. For a CSS code of length~$n+1$, the induction step singles out a physical qubit~$j$ whose factor $U_j$ is diagonal, anti-diagonal, or $X$-preserving (such a qubit always exists unless $k=0$), and then passes to a CSS code of length~$n$; Sections~\ref{sec:factors} and~\ref{sec:reduction} develop these two steps, respectively.
 
\section{Conditions on a CSS Code Forcing a Single-Qubit Factor to Be Diagonal, Anti-Diagonal, or \texorpdfstring{$X$}{X}-Preserving}\label{sec:factors}
 
In this section, we derive sufficient conditions on a CSS code under which a transversal physical gate $U=\bigotimes_{i=1}^n U_i$ realizing a logical diagonal gate has a factor that is diagonal, anti-diagonal, or $X$-preserving. Proposition~\ref{prop:forced} shows that a factor $U_j$ is diagonal if coordinate~$j$ is identically zero in $C_2$, and that $U_j$ commutes with $X$ if $e_j\in C_2$. Lemma~\ref{lem:test} provides conditions, in terms of vectors in $C_2$ and $C_2^\perp$, under which $U_j$ is $Z$-preserving or $X$-preserving. Lemma~\ref{lem:kzero} shows that if no factor $U_i$ is diagonal, anti-diagonal, or $X$-preserving, then the CSS code encodes zero logical qubits. Throughout this section, $\Q=\CSS{C_1}{C_2}$ denotes a CSS code of length $n\ge1$. We begin with an elementary fact about tensor products; see~\cite[Theorem~5.15]{Con} for a proof.
 
\begin{proposition}\label{prop:tensor}
Let $m\ge1$, $p_1, \ldots, p_m \ge 1$, and $q_1, \ldots, q_m \ge 1$ be integers, and suppose that $\xi_1\otimes\cdots\otimes\xi_m=\xi'_1\otimes\cdots\otimes\xi'_m\neq0$, where $\xi_i, \xi'_i \in \CC^{p_i \times q_i}$ for every $i \in [m]$. Then there exist scalars $c_1,\dots,c_m \in \CC$ with $c_1\cdots c_m=1$ such that $\xi'_i=c_i\xi_i$ for every $i\in[m]$.
\end{proposition}
 
We now show how conditions on coordinate~$j$ of $C_2$ force the tensor factor $U_j$ to be diagonal or to commute with $X$.
 
\begin{proposition}\label{prop:forced}
Let $U$ be a transversal physical gate realizing a logical diagonal gate on $\Q$, and let $j\in[n]$.
\begin{enumerate}[label=(\alph*)]
  \item If coordinate~$j$ is identically zero in $C_2$, then $U_j$ is diagonal.
  \item If $e_j\in C_2$, then $U_j\ket+=\gamma \ket+$ for some $\gamma \in\CC$ with $|\gamma|=1$. In particular, $U_j$ commutes with $X$, and hence $U_j$ is $X$-preserving.
\end{enumerate}
\end{proposition}
\begin{proof}
Let $S=[n]\setminus\{j\}$. By~\eqref{eq:hyp}, $U\ket{\mathbf{0}_n+C_2}=\expi{\lambda_{\mathbf{0}_n}}\ket{\mathbf{0}_n+C_2}$ for some $\lambda_{\mathbf{0}_n}\in\RR$.
 
(a) Since $x(j)=0$ for every $x\in C_2$, we have $\ket{\mathbf{0}_n+C_2}=\ket{0}_j\otimes\chi$, where $\chi:=\frac{1}{\sqrt{|C_2|}}\sum_{x\in C_2}\ket{x_S}$. Hence,
\begin{equation*}
    \expi{\lambda_{\mathbf{0}_n}}\ket{0}_j\otimes\chi = U\ket{\mathbf{0}_n+C_2} = (U_j\ket{0}_j)\otimes(U_S\chi) \neq 0.
\end{equation*}
Proposition~\ref{prop:tensor} thus gives $U_j\ket{0}=c\ket{0}$ for some $c\in\CC$. By unitarity of $U_j$, we have $|c|=1$ and $U_j\ket{1}$ is orthogonal to $U_j \ket{0}=c\ket{0}$, so $U_j\ket{1}=c'\ket{1}$ for some $c'\in\CC$ with $|c'|=1$. Therefore, $U_j$ is diagonal.
 
(b) Since $e_j\in C_2$, we have $C_2=C_2[S]\oplus\langle e_j\rangle$, so $\ket{\mathbf{0}_n+C_2}=\ket{+}_j\otimes\chi'$, where $\chi':=\frac{1}{\sqrt{|C_2[S]|}}\sum_{x\in C_2[S]}\ket{x_S}$. Hence,
\begin{equation*}
    \expi{\lambda_{\mathbf{0}_n}} \ket{+}_j \otimes \chi' = U \ket{\mathbf{0}_n+C_2} = (U_j \ket{+}_j) \otimes (U_S \chi') \neq 0.
\end{equation*}
Applying Proposition~\ref{prop:tensor} and unitarity of $U_j$ as in~(a) yields $U_j\ket+=\gamma\ket+$ and $U_j\ket-=\gamma'\ket-$ for some $\gamma, \gamma'\in\CC$, with $|\gamma|=|\gamma'|=1$. Therefore, $U_j=\gamma\proj{+}+\gamma'\proj{-}$ commutes with $X=\proj{+}-\proj{-}$.
 
When $n=1$ (so $S=\emptyset$), the same proof holds for both~(a) and~(b) upon interpreting $U_\emptyset$ and $\ket{x_\emptyset}$ as the scalar $1\in\CC$ (giving $\chi=\chi'=1$).
\end{proof}
 
For any $y \in C_1/C_2$, the density operator $\proj{y+C_2}$ of the coset state $\ket{y+C_2}$ can be expressed entirely in terms of $X$-stabilizers and logical $Z$-operators. Moreover, any transversal physical gate $U$ that leaves $\ket{y+C_2}$ invariant up to a phase also preserves its reduced density matrices. These two facts are formalized in Lemma~\ref{lem:stabstate} below, whose proof is given in Appendix~\ref{app:stabstate}. For a subset $\omega \subseteq [n]$ of physical qubits and an $n$-qubit operator $V$, we denote by $\Tr_{[n]\setminus\omega}(V)$ the partial trace of $V$ over the qubits outside $\omega$, and by $\Tr(V)$ the trace of $V$~\cite{NC10}.
\begin{lemma}\label{lem:stabstate}
Let $y\in C_1/C_2$. Then the $n$-qubit density operator $\proj{y+C_2}$ is given by
\begin{equation}\label{eq:projector}
  \proj{y+C_2}=\frac{1}{2^n}\sum_{x\in C_2}\ \sum_{f\in C_2^\perp}(-1)^{f\cdot y}\,X(x)Z(f).
\end{equation}
Consequently, for every nonempty subset $\omega\subseteq[n]$ of physical qubits, the reduced density matrix of $\ket{y+C_2}$ on the qubits in $\omega$ is the $|\omega|$-qubit operator given by
\begin{align}
  \rho^y_\omega&:=\Tr_{[n]\setminus\omega}\proj{y+C_2}\nonumber\\
  &=\frac{1}{2^{|\omega|}}\sum_{x\in C_2[\omega]}\ \sum_{f\in C_2^\perp[\omega]}(-1)^{f\cdot y}\,X(x_\omega)Z(f_\omega).\label{eq:reducedstate}
\end{align}
Moreover, if $U$ is a transversal physical gate and $U\ket{y+C_2}$ is a multiple of $\ket{y+C_2}$, then $U_\omega\rho^y_\omega U_\omega^\dagger=\rho^y_\omega$.
\end{lemma}
 
Using Lemma~\ref{lem:stabstate}, we next establish conditions in terms of supports of vectors in $C_2$ and $C_2^\perp$ under which $U_j$ is $Z$-preserving or $X$-preserving.
\begin{lemma}\label{lem:test}
Let $U$ be a transversal physical gate such that $U\ket{y+C_2}$ is a multiple of $\ket{y+C_2}$ for some $y\in C_1/C_2$, and let $j\in[n]$.
\begin{enumerate}[label=(\alph*)]
  \item If there exists $x\in C_2$ with $x(j)=1$ such that $f\npreceq x$ for every $f\in C_2^\perp$ with $f(j)=1$, then $U_j$ is $X$-preserving.
  \item If there exists $f\in C_2^\perp$ with $f(j)=1$ such that $x\npreceq f$ for every $x\in C_2$ with $x(j)=1$, then $U_j$ is $Z$-preserving, i.e., diagonal or anti-diagonal.
\end{enumerate}
\end{lemma}
\begin{proof}
(a) Let $\omega=\Supp(x)$ and $\omega'=\omega\setminus\{j\}$. Every $f'\in C_2^\perp[\omega]$ satisfies $f'\preceq x$, and hence $f'(j)=0$ by hypothesis. Grouping the terms of~\eqref{eq:reducedstate} according to $x'(j) \in \{0,1\}$, where $x' \in C_2[\omega]$, and placing qubit~$j$ first, we obtain $\rho^y_\omega=I_2\otimes M_0+X\otimes M_1$, where
\begin{equation*}
  M_1=\frac{1}{2^{|\omega|}}\sum_{(x',f')}(-1)^{f'\cdot y}\,X(x'_{\omega'})Z(f'_{\omega'}),
\end{equation*}
the sum running over all pairs $(x',f')\in C_2[\omega]\times C_2^\perp[\omega]$ with $x'(j)=1$. Each such pair is uniquely determined by $(x'_{\omega'},f'_{\omega'})$, so distinct pairs yield distinct Pauli operators, which are linearly independent. Since the pair $(x,\mathbf{0}_n)$ occurs, we have $M_1\neq0$. As $U_jXU_j^\dagger$ is traceless, Hermitian, and unitary, $U_jXU_j^\dagger=n_xX+n_yY+n_zZ$ for a real unit vector $(n_x,n_y,n_z)$~\cite[Section~2]{BMPRV99}. With $U':=U_{\omega'}$, the invariance $U_\omega\rho^y_\omega U_\omega^\dagger=\rho^y_\omega$ from Lemma~\ref{lem:stabstate} reads
\begin{align*}
  I_2\otimes U'M_0U'^\dagger &+ (n_x X+ n_y Y+ n_z Z)\otimes U'M_1U'^\dagger \\
  &= I_2\otimes M_0 + X\otimes M_1.
\end{align*}
Since $\{I_2,X,Y,Z\}$ is a basis of $\CC^{2\times2}$, comparing the $Y$- and $Z$-components on qubit~$j$ gives $n_yU'M_1U'^\dagger=n_zU'M_1U'^\dagger=0$. As $U'$ is unitary and $M_1\neq0$, we have $U'M_1U'^\dagger\neq0$, so $n_y=n_z=0$ (hence $n_x=\pm1$) and $U_jXU_j^\dagger=\pm X$.
 
(b) The same argument, with $\omega=\Supp(f)$ and the roles of $X$ and $Z$ exchanged, gives $U_jZU_j^\dagger=\pm Z$.
 
In both~(a) and~(b), when $\omega=\{j\}$ (so $\omega'=\emptyset$), the same proof holds upon interpreting empty tensor factors (including $U'$) as the scalar $1\in\CC$.
\end{proof}
 
The following lemma shows that if a transversal physical gate $U$ realizes a logical diagonal gate on $\Q$ and no tensor factor of $U$ is diagonal, anti-diagonal, or $X$-preserving, then $\Q$ encodes no logical qubits.
\begin{lemma}\label{lem:kzero}
Let $U$ be a transversal physical gate realizing a logical diagonal gate on $\Q$. If no tensor factor of $U$ is $Z$-preserving or $X$-preserving, then $C_1=C_2$, i.e., $k=0$. Equivalently, if $k\ge 1$, then at least one tensor factor of $U$ is diagonal, anti-diagonal, or $X$-preserving.
\end{lemma}
\begin{proof}
Since every linear code is spanned by its minimal vectors~\cite[Lemma~2.1]{AB98}, it suffices to show that every minimal vector of $C_2^\perp$ lies in $C_1^\perp$; this yields $C_2^\perp\subseteq C_1^\perp$, and hence $C_1=C_2$ (as $C_2\subseteq C_1$). Accordingly, let $f$ be a minimal vector of $C_2^\perp$, set $\omega:=\Supp(f)$, and fix $j\in\omega$. By~\eqref{eq:hyp}, Lemma~\ref{lem:test} applies with $y=\mathbf{0}_n$.
 
We first show that $C_2[\omega]=\{\mathbf{0}_n,f\}$. Since $U_j$ is not $Z$-preserving, Lemma~\ref{lem:test}(b) yields a vector $\widetilde{x}\in C_2[\omega]$ with $\widetilde{x}(j)=1$. On the other hand, for any $x\in C_2[\omega]$ with $x(j)=1$, since $U_j$ is not $X$-preserving, Lemma~\ref{lem:test}(a) gives $f'\in C_2^\perp$ with $f'(j)=1$ such that $f'\preceq x\preceq f$; minimality of~$f$ forces $f'=x=f$. Thus, $f=\widetilde{x}$ is the unique vector in $C_2[\omega]$ with $j$-th coordinate~$1$. For any $x\in C_2[\omega]$ with $x(j)=0$, the vector $f\oplus x\in C_2[\omega]$ has $j$-th coordinate~$1$ and therefore equals~$f$, giving $x=\mathbf{0}_n$. Hence, $C_2[\omega]=\{\mathbf{0}_n,f\}$.
 
Moreover, $C_2^\perp[\omega]=\{\mathbf{0}_n,f\}$ by minimality of $f \in C_2^\perp$. Hence, by~\eqref{eq:reducedstate}, for every $y\in C_1/C_2$,
\begin{equation*}
  \rho^y_\omega=\frac{1}{2^{|\omega|}}\bigl(I+X(f_\omega)\bigr)\bigl(I+(-1)^{f\cdot y}Z(f_\omega)\bigr),
\end{equation*}
where $I:=I_{2^{|\omega|}}$. Suppose that $f\notin C_1^\perp$. Since $f\in C_2^\perp\setminus C_1^\perp$, some $y\in C_1/C_2$ has $f\cdot y$ odd, and then $\rho^{\mathbf{0}_n}_\omega+\rho^y_\omega=2^{1-|\omega|}\bigl(I+X(f_\omega)\bigr)$. By~\eqref{eq:hyp} and Lemma~\ref{lem:stabstate}, both summands are invariant under conjugation by~$U_\omega$, so $U_\omega X(f_\omega)U_\omega^\dagger=X(f_\omega)$, i.e., $\bigotimes_{i\in\omega}U_iXU_i^\dagger=\bigotimes_{i\in\omega}X$. Proposition~\ref{prop:tensor} therefore gives $U_iXU_i^\dagger=c_iX$ with $c_i\in\CC$ for every $i\in\omega$. Squaring yields $c_i^2=1$ (so $c_i=\pm1$) for every $i\in\omega$, contradicting the assumption that $U_j$ is not $X$-preserving. Therefore, $f\in C_1^\perp$.
\end{proof}
 
\section{Transforming the Action of a Transversal Physical Gate from a CSS Code of Length \texorpdfstring{$n+1$}{n+1} to the Corresponding Reduced Code of Length \texorpdfstring{$n$}{n}}\label{sec:reduction}
 
In this section, we express the coset states of a CSS code in terms of the coset states of its reduced code at a physical qubit~$j$ (Lemma~\ref{lem:reduction}). Using this relation, we show that if a transversal physical gate $U = \bigotimes_{i=1}^{n+1} U_i$ realizes a logical diagonal gate on the code and either $U_j$ is diagonal or $e_j \in C_2$, then $U_S$ (where $S = [n+1] \setminus \{j\}$) realizes a logical diagonal gate on the reduced CSS code. Moreover, any transversal physical diagonal gate $D_S$ satisfying $D_S \doteq U_S$ on the reduced code extends, via a diagonal factor at qubit~$j$, to a transversal physical diagonal gate $D$ with $D \doteq U$ on the original code (Lemmas~\ref{lem:diagred} and~\ref{lem:plusred}). Finally, when $U_j$ commutes with $X$ and $e_j \notin C_2$, we first pass to an enlarged code in which $X_j$ is a stabilizer (Lemma~\ref{lem:enlarge}). These reductions form the core of the induction step in the proof of Theorem~\ref{thm:main}.
 
Throughout this section, as in Section~\ref{subsec:reduced}, let $n\ge1$, let $C_2\subseteq C_1 \subseteq \F^{n+1}$ be linear codes with $\Q=\CSS{C_1}{C_2}$, and fix $j\in[n+1]$ and $S=[n+1]\setminus\{j\}$, so that $\Qj=\CSS{C_1^{(j)}}{C_2^{(j)}}$ is the reduced CSS code at $j$. For each $u\in C_1$ and $\nu \in\{0,1\}$, we define $\psi_\nu(u)\in(\CC^2)^{\otimes n}$ by
\begin{equation}\label{eq:split}
\ket{u+C_2}=\ket0_j\otimes\psi_0(u)+\ket1_j\otimes\psi_1(u);
\end{equation}
that is, $\psi_\nu(u)=\tfrac{1}{\sqrt{|C_2|}}\sum_{v\in u+C_2:\,v(j)=\nu}\ket{v_S}$. 
 
\begin{lemma}\label{lem:reduction}
Let $u\in C_1$.
\begin{enumerate}[label=(\alph*)]
    \item If coordinate~$j$ is identically zero in $C_2$, then $\ket{u+C_2}=\ket{u(j)}_j\otimes\ket{u_S+C_2^{(j)}}$.
    \item If $b\in C_2$ satisfies $b(j)=1$, then
    \begin{align*}
      \ket{u+C_2}=\tfrac{1}{\sqrt{2}}\bigl(&\ket{u(j)}_j\otimes\ket{u_S+C_2^{(j)}}\\
      &+\ket{u(j)\oplus 1}_j\otimes\ket{(u\oplus b)_S+C_2^{(j)}}\bigr).
    \end{align*}
    In particular, if $e_j\in C_2$, then $\ket{u+C_2}=\ket{+}_j\otimes\ket{u_S+C_2^{(j)}}$ for every $u\in C_1$, and $\Q=\ket{+}_j\otimes\Qj$.
    \item Each $\psi_\nu(u)$ is either $0$ or a positive multiple of a coset state of $\Qj$, and every coset state of $\Qj$ is a positive multiple of $\psi_\nu(u)$ for some $u\in C_1$ and $\nu\in\{0,1\}$.
\end{enumerate}
\end{lemma}
\begin{proof}
(a) Since $C_2=C_2[S]$, every vector in $u+C_2$ has $j$-th coordinate~$u(j)$. The restriction $x\mapsto x_S$ maps $C_2$ bijectively onto $C_2^{(j)}=\short_j(C_2)$, so $|C_2|=|C_2^{(j)}|$. Thus, it maps $u+C_2$ bijectively onto $u_S+C_2^{(j)}$, with $u_S\in C_1^{(j)}=\punc_j(C_1)$. This yields $\ket{u+C_2}=\ket{u(j)}_j\otimes\ket{u_S+C_2^{(j)}}$.
 
(b) Since $b(j)=1$, the linear map $x\mapsto x(j)$ on $C_2$ is onto with kernel $C_2[S]$. Hence $C_2=C_2[S]\sqcup\bigl(b+C_2[S]\bigr)$. As $x\mapsto x_S$ maps $C_2[S]$ bijectively onto $C_2^{(j)}$, we have $|C_2|=2|C_2^{(j)}|$. Partition $u+C_2$ into the cosets $u+C_2[S]$ and $(u\oplus b)+C_2[S]$. Under $x\mapsto x_S$, these map bijectively onto the cosets $u_S+C_2^{(j)}$ and $(u\oplus b)_S+C_2^{(j)}$ in $C_1^{(j)}$, respectively. Therefore,
\begin{align*}
  \ket{u+C_2}
  &=\frac{1}{\sqrt{2|C_2^{(j)}|}}\biggl(\ket{u(j)}_j\otimes\sum_{v\in u+C_2[S]}\ket{v_S}\\
  &\qquad +\ket{u(j)\oplus 1}_j\otimes\sum_{v\in(u\oplus b)+C_2[S]}\ket{v_S}\biggr)\\
  &=\tfrac{1}{\sqrt{2}}\bigl(\ket{u(j)}_j\otimes\ket{u_S+C_2^{(j)}}\\
  &\qquad +\ket{u(j)\oplus 1}_j\otimes\ket{(u\oplus b)_S+C_2^{(j)}}\bigr).
\end{align*}
When $e_j\in C_2$, taking $b=e_j$ yields $(u\oplus e_j)_S=u_S$, so $\ket{u+C_2}=\ket{+}_j\otimes\ket{u_S+C_2^{(j)}}$ for every $u\in C_1$. Since $u_S$ ranges over $C_1^{(j)}$ as $u$ ranges over $C_1$, we get $\Q=\ket{+}_j\otimes\Qj$.
 
(c) The first claim follows by comparing~(a) and~(b) with~\eqref{eq:split}. In case~(a), $\psi_{u(j)}(u)=\ket{u_S+C_2^{(j)}}$ and $\psi_{u(j)\oplus 1}(u)=0$. In case~(b), $\psi_{u(j)}(u)=\tfrac{1}{\sqrt{2}}\ket{u_S+C_2^{(j)}}$ and $\psi_{u(j)\oplus 1}(u)=\tfrac{1}{\sqrt{2}}\ket{(u\oplus b)_S+C_2^{(j)}}$. For the second claim, let $z\in C_1^{(j)}$, choose $u\in C_1$ with $u_S=z$, and set $\nu=u(j)$. Then $\ket{z+C_2^{(j)}}$ equals $\psi_\nu(u)$ in case~(a) and $\sqrt{2}\,\psi_\nu(u)$ in case~(b).
\end{proof}
 
The next two lemmas apply Lemma~\ref{lem:reduction} in the two cases where either $U_j$ is diagonal or $e_j\in C_2$.
\begin{lemma}\label{lem:diagred}
Let $U=\bigotimes_{i=1}^{n+1}U_i$ be a transversal physical gate that realizes a logical diagonal gate on $\Q$ with phases $\lambda_u$, and suppose that $U_j=\diag(\mu_0,\mu_1)$.
\begin{enumerate}[label=(\alph*)]
  \item $U_S\psi_\nu(u)=\mu_\nu^{-1}\expi{\lambda_u}\psi_\nu(u)$ for all $u\in C_1$ and $\nu\in\{0,1\}$. Consequently, $U_S$ realizes a logical diagonal gate on $\Qj$.
  \item If $D_S$ is a transversal physical diagonal gate on the qubits in $S$ with $D_S\doteq U_S$ on $\Qj$, then $D:=U_j\otimes D_S$, with $U_j$ acting on qubit $j$, is a transversal physical diagonal gate with $D\doteq U$ on $\Q$.
\end{enumerate}
\end{lemma}
\begin{proof}
(a) For any $u\in C_1$, using~\eqref{eq:split} together with $U_j=\diag(\mu_0,\mu_1)$ and~\eqref{eq:hyp}, we obtain $U\ket{u+C_2}$ in two forms:
\begin{equation*}
  \sum_{\nu\in\{0,1\}}\mu_\nu\ket{\nu}_j\otimes\bigl(U_S\psi_\nu(u)\bigr)
  = \sum_{\nu\in\{0,1\}}\expi{\lambda_u}\ket{\nu}_j\otimes\psi_\nu(u).
\end{equation*}
For $\nu\in\{0,1\}$, comparing the $\ket{\nu}_j$-terms yields $U_S\psi_\nu(u)=\mu_\nu^{-1}\expi{\lambda_u}\psi_\nu(u)$. By Lemma~\ref{lem:reduction}(c), every coset state of $\Qj$ is therefore an eigenvector of $U_S$, so $U_S$ realizes a logical diagonal gate on $\Qj$.
 
(b) Suppose $D_S\chi=\gamma U_S\chi$ for all $\chi\in\Qj$. Since each $\psi_\nu(u)$ lies in $\Qj$ by Lemma~\ref{lem:reduction}(c), for any $u\in C_1$:
\begin{equation*}
  D\ket{u+C_2}
  = \sum_{\nu\in\{0,1\}}\mu_\nu\ket{\nu}_j\otimes\bigl(D_S\psi_\nu(u)\bigr)
  = \gamma U\ket{u+C_2}.
\end{equation*}
Hence $D\doteq U$ on $\Q$.
\end{proof}
 
\begin{lemma}\label{lem:plusred}
Let $U=\bigotimes_{i=1}^{n+1}U_i$ be a transversal physical gate that realizes a logical diagonal gate on $\Q$ with phases $\lambda_u$, and suppose that $e_j\in C_2$. Let $\gamma$ be as in Proposition~\ref{prop:forced}(b), so that $U_j\ket+=\gamma\ket+$.
\begin{enumerate}[label=(\alph*)]
  \item $U_S\ket{u_S+C_2^{(j)}}=\gamma^{-1}\expi{\lambda_u}\ket{u_S+C_2^{(j)}}$ for every $u\in C_1$. Consequently, $U_S$ realizes a logical diagonal gate on $\Qj$.
  \item If $D_S$ is a transversal physical diagonal gate on the qubits in $S$ with $D_S\doteq U_S$ on $\Qj$, then $D:=I_2\otimes D_S$, with $I_2$ acting on qubit $j$, is a transversal physical diagonal gate with $D\doteq U$ on $\Q$.
\end{enumerate}
\end{lemma}
\begin{proof}
For $u\in C_1$, let $\chi_u:=\ket{u_S+C_2^{(j)}}$. By Lemma~\ref{lem:reduction}(b), $\ket{u+C_2}=\ket{+}_j\otimes\chi_u$, and the vectors $\chi_u$ are precisely the coset states of $\Qj$.
 
(a) For any $u\in C_1$, using~\eqref{eq:hyp} together with $U_j\ket{+}=\gamma\ket{+}$, we obtain $U\ket{u+C_2}$ in two forms:
\begin{equation*}
  \gamma\ket{+}_j\otimes\bigl(U_S\chi_u\bigr)
  = \expi{\lambda_u}\ket{+}_j\otimes\chi_u.
\end{equation*}
Hence $U_S\chi_u=\gamma^{-1}\expi{\lambda_u}\chi_u$ for all $u\in C_1$, so $U_S$ realizes a logical diagonal gate on $\Qj$.
 
(b) Suppose $D_S\chi=\alpha U_S\chi$ for all $\chi\in\Qj$. Since $\chi_u\in\Qj$, every $u\in C_1$ satisfies $D\ket{u+C_2}
  = \ket{+}_j\otimes\bigl(D_S\chi_u\bigr)
  = \alpha\gamma^{-1}U\ket{u+C_2}$. Hence $D\doteq U$ on $\Q$.
\end{proof}
 
If $e_j\notin C_2$ but $U_j$ commutes with $X$, we consider the enlarged CSS code $\hQ$ at~$j$ (Definition~\ref{def:enlarged}), in which $e_j\in\widehat C_2$, so that Lemma~\ref{lem:plusred} applies to $\hQ$.
\begin{lemma}\label{lem:enlarge}
Let $U=\bigotimes_{i=1}^{n+1}U_i$ be a transversal physical gate that realizes a logical diagonal gate on $\Q$ with phases $\lambda_u$, and suppose that $e_j\notin C_2$ and $U_jX=XU_j$.
\begin{enumerate}[label=(\alph*)]
  \item $U\ket{u+\widehat C_2}=\expi{\lambda_u}\ket{u+\widehat C_2}$ for every $u\in C_1$. Consequently, $U$ realizes a logical diagonal gate on $\hQ$.
  \item If a transversal physical diagonal gate $D$ satisfies $D\doteq U$ on $\hQ$, then $D\doteq U$ on $\Q$.
\end{enumerate}
\end{lemma}
\begin{proof}
Since $\widehat C_2=C_2\sqcup(e_j+C_2)$, for every $u\in C_1$,
\begin{equation}\label{eq:enlargeplus}
  \ket{u+\widehat C_2}=\tfrac{1}{\sqrt{2}}\bigl(\ket{u+C_2}+X_j\ket{u+C_2}\bigr).
\end{equation}
Moreover, every $w\in\widehat C_1=C_1+\langle e_j\rangle$ equals $u$ or $u\oplus e_j$ for some $u\in C_1$. If $w=u\oplus e_j$, then since $e_j\in\widehat C_2$, we have $w+\widehat C_2=(u\oplus e_j)+\widehat C_2=u+\widehat C_2$. Thus every coset of $\widehat C_2$ in $\widehat C_1$ is of the form $u+\widehat C_2$ with $u\in C_1$.
 
(a) Since $U_jX=XU_j$, the gate $U$ commutes with $X_j$. For any $u\in C_1$, applying $U$ to~\eqref{eq:enlargeplus}, commuting $U$ past $X_j$, and using~\eqref{eq:hyp} gives $U\ket{u+\widehat C_2}=\expi{\lambda_u}\ket{u+\widehat C_2}$. Since every coset state of $\hQ$ is of this form, $U$ realizes a logical diagonal gate on $\hQ$.
 
(b) Suppose $D\psi=\gamma U\psi$ for all $\psi\in\hQ$, and let $u\in C_1$. By~(a), $D\ket{u+\widehat C_2}=\gamma\expi{\lambda_u}\ket{u+\widehat C_2}$. Since $D$ is diagonal and $\ket{u+\widehat C_2}$ is a uniform superposition of the computational basis states $\ket{v}$ with $v\in u+\widehat C_2$, comparing coefficients gives $D\ket{v}=\gamma\expi{\lambda_u}\ket{v}$ for every $v\in u+\widehat C_2$. In particular, this holds for every $v\in u+C_2$, so $D\ket{u+C_2}=\gamma\expi{\lambda_u}\ket{u+C_2}=\gamma U\ket{u+C_2}$. Hence, $D\doteq U$ on $\Q$.
\end{proof}

\section{Transversal Physical \texorpdfstring{$Z$}{Z}-Rotations Suffice to Realize Logical Diagonal Gates in CSS Codes}\label{sec:proof}
In this section, we prove Theorem~\ref{thm:main} and Theorem~\ref{thm:pauli} together, by induction on the number of physical qubits. We begin with an elementary observation covering the case in which the CSS code encodes no logical qubits.

\begin{proposition}\label{prop:k0}
Let $\Q=\CSS{C_1}{C_2}$ be a CSS code of length $n$ with $k=0$, i.e., $C_1=C_2$, so that $C_1/C_2=\{\mathbf{0}_n\}$. If a transversal physical gate $U$ realizes a logical diagonal gate on $\Q$, then $D:=I_2\otimes\cdots\otimes I_2=I_{2^n}$ satisfies $D\doteq U$ on $\Q$.
\end{proposition}
\begin{proof}
Since $k=0$, the code $\Q$ is spanned by the single coset state $\ket{\mathbf{0}_n+C_2}$, and $U\ket{\mathbf{0}_n+C_2}=\expi{\lambda_{\mathbf{0}_n}}\ket{\mathbf{0}_n+C_2}$ by~\eqref{eq:hyp}. Hence, $D\psi=\exp\{-\iota\lambda_{\mathbf{0}_n}\}\,U\psi$ for all $\psi\in\Q$.
\end{proof}

To prove Theorem~\ref{thm:pauli} along with Theorem~\ref{thm:main}, we keep track of the individual tensor factors using the following notion. For single-qubit unitaries $V$ and $W$, we say that $W$ is \emph{admissible for} $V$ if, up to a global phase,
\begin{enumerate}
  \item $W\in\{V,ZV\}$ when $V$ is diagonal,
  \item $W\in\{VX,ZVX\}$ when $V$ is anti-diagonal, or
  \item $W\in\{I_2,Z\}$ when $V$ is not $Z$-preserving,
\end{enumerate}
where the three cases for $V$ are mutually exclusive and exhaustive. The first statement of Theorem~\ref{thm:pauli} asserts that each $D_i$ can be chosen to be admissible for $U_i$. We record the following basic properties of admissibility:
\begin{enumerate}[label=(A\arabic*)]
  \item $W$ is admissible for $V$ if and only if $W$ is admissible for $VX$;
  \item $W$ is admissible for $V$ if and only if $W$ is admissible for $ZV$;
  \item if $W$ is admissible for $V$, then $ZW$ is also admissible for $V$;
  \item if $V$ is diagonal, then $V$ is admissible for itself;
  \item $I_2$ is admissible for every $V$ that is not $Z$-preserving;
  \item $I_2$ is admissible for every $V$ that commutes with $X$.
\end{enumerate}
Properties~(A1)--(A5) follow immediately from the definition and the relations $X^2=Z^2=I_2$. For~(A6), a $Z$-preserving $V$ that commutes with $X$ is a scalar multiple of $I_2$ ($V$ diagonal) or of $X$ ($V$ anti-diagonal); otherwise, (A5) applies.

We prove the following statement for every $n\ge 1$ by induction on $n$:
\begin{quote}
$P(n)$: \emph{For all linear codes $C_2\subseteq C_1\subseteq\F^n$ and every transversal physical gate $U=U_1\otimes\cdots\otimes U_n$ that realizes a logical diagonal gate on $\CSS{C_1}{C_2}$, there exist diagonal single-qubit unitaries $D_1,\dots,D_n$, with $D_i$ admissible for $U_i$ for every $i\in[n]$, such that $D:=D_1\otimes\cdots\otimes D_n$ satisfies $D\doteq U$ on $\CSS{C_1}{C_2}$.}
\end{quote}

Theorem~\ref{thm:main} and the first statement of Theorem~\ref{thm:pauli} follow from $P(n)$: if $D\psi=\gamma U\psi$ for all $\psi\in\Q$ with $|\gamma|=1$, then replacing $D_1$ with $\gamma^{-1}D_1$, which changes $D_1$ only by a phase, yields the first claim of Theorem~\ref{thm:main}. The second claim then follows directly from the observation that $\diag(\expi{\alpha},\expi{\beta})=\expi{\alpha}\RZ(\beta-\alpha)$ in Section~\ref{subsubsec:z-rot}.

\subsection{Proof of \texorpdfstring{$P(n)$}{P(n)}: Induction on the Number of Physical Qubits}\label{subsec:induction}
 
\emph{Base case.} Let $U=U_1$ realize a logical diagonal gate on a CSS code $\Q=\CSS{C_1}{C_2}$ of length~$1$. If $C_2=\{0\}$, then $U_1$ is diagonal by Proposition~\ref{prop:forced}(a), and $D_1=U_1$ is admissible for $U_1$ by~(A4). Otherwise, $C_2=C_1=\F$, so $k=0$, and $D_1=I_2$ satisfies $D_1\doteq U_1$ on $\Q$ by Proposition~\ref{prop:k0}; since $U_1$ commutes with $X$ by Proposition~\ref{prop:forced}(b), $D_1$ is admissible for $U_1$ by~(A6). (For $C_2=C_1=\{0\}$, Proposition~\ref{prop:k0} would also allow $D_1=I_2$, but $I_2$ need not be admissible for $U_1$; this is why the construction invokes Proposition~\ref{prop:k0} only when $I_2$ is admissible.) Thus, $P(1)$ holds.

\emph{Induction step.} Let $n\ge1$, and assume $P(n)$. Let $C_2\subseteq C_1\subseteq\F^{n+1}$ be linear codes, and let $\Q=\CSS{C_1}{C_2}$ be a CSS code of length $n+1$. Let $U=U_1\otimes\cdots\otimes U_{n+1}$ be a transversal physical gate that realizes a logical diagonal gate on $\Q$. We wish to find a transversal physical diagonal gate $D=D_1\otimes\cdots\otimes D_{n+1}$ with $D\doteq U$ on $\Q$ and with $D_i$ admissible for $U_i$ for every $i\in[n+1]$. We consider the following cases, which are exhaustive; Cases~1--3 are mutually exclusive, whereas Cases~3(a) and~3(b) may overlap, in which case either may be used:
\begin{enumerate}[label=\emph{Case \arabic*:}, leftmargin=*]
    \item coordinate $j$ is identically zero in $C_2$ for some $j \in [n+1]$;
    \item no coordinate is identically zero in $C_2$, and $e_j\in C_2$ for some $j \in [n+1]$;
    \item no coordinate is identically zero in $C_2$, and $e_i\notin C_2$ for every $i \in [n+1]$, which splits into three subcases:
    \begin{enumerate}[label=\emph{Case 3(\alph*):}, leftmargin=*]
        \item $U_j$ is $Z$-preserving for some $j \in [n+1]$;
        \item $U_j$ is $X$-preserving for some $j \in [n+1]$;
        \item for every $i \in [n+1]$, $U_i$ is neither $Z$-preserving nor $X$-preserving.
    \end{enumerate}
\end{enumerate}

In each of Cases~1, 2, 3(a), and~3(b), a qubit~$j$ is singled out, and $S=[n+1]\setminus\{j\}$. The factors $D_i$ with $i\neq j$ are those of a transversal physical diagonal gate on the remaining $n$ qubits obtained from $P(n)$, applied to a reduced code and to the transversal physical gate formed by the current factors $U_i$ ($i\neq j$); hence, each such $D_i$ is admissible for the current $U_i$. Moreover, the modifications $U\mapsto UX(b)$ with $b\in C_2$ (Case 3(a)) and $U\mapsto Z(f)U$ with $f\in C_2^\perp$ (Case 3(b)) used below replace each factor $U_i$ with $U_iX^{b(i)}$ or $Z^{f(i)}U_i$, respectively, which by~(A1) and~(A2) does not change which single-qubit unitaries are admissible for it. It therefore remains to verify, in each case, that $D_j$ is admissible for $U_j$.

\emph{Case~1: Coordinate $j$ is identically zero in $C_2$ for some $j \in [n+1]$.} By Proposition~\ref{prop:forced}(a), $U_j$ is diagonal. By Lemma~\ref{lem:diagred}(a), $U_S$ realizes a logical diagonal gate on the reduced code $\Qj$ of length $n$, so $P(n)$ yields a transversal physical diagonal gate $D_S$ with $D_S\doteq U_S$ on $\Qj$. By Lemma~\ref{lem:diagred}(b), $D:=U_j\otimes D_S$ satisfies $D\doteq U$ on $\Q$, and $D_j=U_j$ is admissible for $U_j$ by~(A4).

\emph{Case~2: No coordinate is identically zero in $C_2$, and $e_j\in C_2$ for some $j \in [n+1]$.} By Lemma~\ref{lem:plusred}(a), $U_S$ realizes a logical diagonal gate on $\Qj$, so $P(n)$ yields a transversal physical diagonal gate $D_S$ with $D_S\doteq U_S$ on $\Qj$. By Lemma~\ref{lem:plusred}(b), $D:=I_2\otimes D_S$ satisfies $D\doteq U$ on $\Q$. Since $U_j$ commutes with $X$ by Proposition~\ref{prop:forced}(b), $D_j=I_2$ is admissible for $U_j$ by~(A6).

\emph{Case~3(a): $U_j$ is $Z$-preserving for some $j \in [n+1]$.} If $U_j$ is anti-diagonal, choose $b\in C_2$ with $b(j)=1$, which exists since coordinate $j$ is not identically zero in $C_2$, and replace $U$ by $UX(b)$; since $X(b)$ is a stabilizer, $UX(b)$ agrees with $U$ on $\Q$ (i.e., $UX(b) \psi = U \psi$ for all $\psi \in \Q$), and its $j$-th factor $U_jX$ is diagonal. Thus, we may assume that $U_j$ is diagonal, and, as in Case~1, Lemma~\ref{lem:diagred} and $P(n)$ yield $D:=U_j\otimes D_S$ with $D\doteq U$ on $\Q$. Here $D_j$ is the original $U_j$ or $U_jX$, which is admissible for the original $U_j$ by~(A4) and~(A1).

\emph{Case~3(b): $U_j$ is $X$-preserving for some $j \in [n+1]$.} Since $e_j\notin C_2=(C_2^\perp)^\perp$, there exists $f\in C_2^\perp$ with $f(j)=1$. If $U_jXU_j^\dagger=-X$, we replace $U$ by $Z(f)U$, which still realizes a logical diagonal gate on $\Q$, since $Z(f)\ket{y+C_2}=(-1)^{f\cdot y}\ket{y+C_2}$, and whose $j$-th factor $ZU_j$ commutes with $X$. Thus, we may assume that $U_jX=XU_j$. By Lemma~\ref{lem:enlarge}(a), $U$ realizes a logical diagonal gate on the enlarged code $\hQ$, in which $e_j\in\widehat C_2$. Applying Lemma~\ref{lem:plusred} to $\hQ$, and $P(n)$ to the reduced code of $\hQ$ at $j$, we obtain $D:=I_2\otimes D_S$ with $D\doteq U$ on $\hQ$, and hence on $\Q$ by Lemma~\ref{lem:enlarge}(b). Moreover, $D_j=I_2$ is admissible for the current $j$-th factor by~(A6). If $U$ was replaced by $Z(f)U$, then we have $Z(f)D\doteq U$ on $\Q$, as $Z(f)^2=I_{2^{n+1}}$. Furthermore, for each $i\in[n+1]$, since $D_i$ is admissible for $Z^{f(i)}U_i$, it follows from~(A2) and~(A3) that $Z^{f(i)}D_i$ is admissible for $U_i$.

\emph{Case~3(c): For every $i \in [n+1]$, $U_i$ is neither $Z$-preserving nor $X$-preserving.} By Lemma~\ref{lem:kzero}, $\Q$ encodes no logical qubits, i.e., $k = 0$. Hence, by Proposition~\ref{prop:k0}, $D := I_{2^{n+1}} = I_2 \otimes \cdots \otimes I_2$ satisfies $D \doteq U$ on $\Q$, and $D_i=I_2$ is admissible for every $U_i$ by~(A5), since no $U_i$ is $Z$-preserving.

This completes the induction step, establishing $P(n)$ for all $n \ge 1$ and, consequently, Theorem~\ref{thm:main} and the first statement of Theorem~\ref{thm:pauli}. A summary of the cases in the induction step is given in Table~\ref{tab:cases}.
\begin{table*}[t]
\caption{Summary of Cases in the Induction Step}
\label{tab:cases}
\centering
\renewcommand{\arraystretch}{1.25}
\begin{tabularx}{\textwidth}{@{}l >{\raggedright\arraybackslash}X >{\raggedright\arraybackslash}p{5.6cm}@{}}
\toprule
\textbf{Case} & \textbf{Condition} & \textbf{Contribution to $D$} \\
\midrule
Case 1 & Coordinate $j$ is identically zero in $C_2$ for some $j \in [n+1]$ & $D_j = U_j$ \\
Case 2 & No coordinate is identically zero in $C_2$, and $e_j \in C_2$ for some $j \in [n+1]$ & $D_j = I_2$ \\
Case 3 & No coordinate is identically zero in $C_2$, and $e_i \notin C_2$ for every $i \in [n+1]$ & \\
\quad(a) & $U_j$ is $Z$-preserving for some $j \in [n+1]$ & $D_j = U_j$ or $D_j = U_j X$ \\
\quad(b) & $U_j$ is $X$-preserving for some $j \in [n+1]$ & If $U_j X U_j^\dagger = X$, then $D_j = I_2$;  if $U_j X U_j^\dagger = -X$, then $D \mapsto Z(f)D$, so $D_j = Z$ \\
\quad(c) & No $U_i$ is $Z$-preserving or $X$-preserving ($i \in [n+1]$) & $D = I_{2^{n+1}}$ \\
\bottomrule
\end{tabularx}
\end{table*}

\subsection{\texorpdfstring{Proof of the Last Statement of Theorem~\ref{thm:pauli}}{Proof of the Last Statement of Theorem 2}}\label{subsec:lastpauli}
Let $U=U_1\otimes\cdots\otimes U_n$ and $D_1,\dots,D_n$ be as in Theorem~\ref{thm:pauli}, and suppose that no $U_i$ is diagonal or anti-diagonal. By the first statement of Theorem~\ref{thm:pauli}, each $D_i \in \{I_2, Z\}$ up to a phase, so $D_1\otimes\cdots\otimes D_n$ is a scalar multiple of $Z(g)$ for some $g\in\F^n$, whence $Z(g)\doteq U$ on $\Q$. By~\eqref{eq:hyp}, the vector 
\begin{equation*}
    Z(g)\ket{\mathbf{0}_n+C_2}=\frac{1}{\sqrt{|C_2|}}\sum_{x\in C_2}(-1)^{g\cdot x}\ket{x}
\end{equation*}
is therefore a scalar multiple of $\ket{\mathbf{0}_n+C_2}=\tfrac{1}{\sqrt{|C_2|}}\sum_{x\in C_2}\ket{x}$; comparing the coefficients of $\ket{x}$ and $\ket{\mathbf{0}_n}$ gives $(-1)^{g\cdot x}=1$ for every $x\in C_2$, i.e., $g\in C_2^\perp$. Since $Z(g)\ket{y+C_2}=(-1)^{g\cdot y}\ket{y+C_2}$ for every $y\in C_1/C_2$, $U$ realizes the logical $Z$-type Pauli gate.

We conclude this section with an example of a CSS code on which a transversal physical gate with no diagonal or anti-diagonal factors realizes a logical diagonal gate.  
\begin{example}\label{ex:old}
Consider the $4$-qubit code with $C_2=\langle1100,0011\rangle$, and let $C_1$ be the set of even-weight vectors in $\F^4$, so that the $Z$-type stabilizers are generated by $Z_1Z_2Z_3Z_4$; here $k=1$.

Choosing $\{0000,0110\}$ as coset representatives for $C_1/C_2$, the corresponding logical basis states are $\ket{0000+C_2}=\ket{\Phi^+}_{12}\ket{\Phi^+}_{34}$ and $\ket{0110+C_2}=\ket{\Psi^+}_{12}\ket{\Psi^+}_{34}$, where $\ket{\Phi^+}:=(\ket{00}+\ket{11})/\sqrt2$ and $\ket{\Psi^+}:=(\ket{01}+\ket{10})/\sqrt2$.

For $\vartheta,\vartheta'\in\RR\setminus\pi\mathbb{Z}$, consider the transversal gate
\begin{equation*}
  U=Z\RX(\vartheta)\otimes Z\RX(-\vartheta)\otimes\RX(\vartheta')\otimes\RX(-\vartheta').
\end{equation*}

Since $\RX(\vartheta)=\proj{+}+\expi{\vartheta}\proj{-}$, the gates $\RX(\vartheta)\otimes\RX(-\vartheta)$ and $\RX(\vartheta')\otimes\RX(-\vartheta')$ act as the identity on $\spn\{\ket{++},\ket{--}\}$, which contains $\ket{\Phi^+}$ and $\ket{\Psi^+}$. Moreover, $Z\otimes Z$ fixes $\ket{\Phi^+}$ and negates $\ket{\Psi^+}$. Hence $U\ket{0000+C_2}=\ket{0000+C_2}$ and $U\ket{0110+C_2}=-\ket{0110+C_2}$; that is, $U$ realizes the logical Pauli-$Z$ gate (and acts non-trivially on the code space).

No coordinate is identically zero in $C_2$, and $e_i\notin C_2$ for every $i\in[4]$, so we are in Case~3. Since $\vartheta,\vartheta'\notin\pi\mathbb{Z}$, no factor of $U$ is $Z$-preserving, whereas every factor is $X$-preserving; thus, Case~3(b) applies, say at~$j=1$.
\begin{itemize}
  \item Since $f=1100\in C_2^\perp$ satisfies $f(1)=1$ and $U_1XU_1^\dagger=-X$, we replace $U$ with $Z(f)U=\RX(\vartheta)\otimes\RX(-\vartheta)\otimes\RX(\vartheta')\otimes\RX(-\vartheta')$.
  \item The enlarged codes are $\widehat C_1=\F^4$ and $\widehat C_2=\langle1000,0100,0011\rangle$, so that
  \begin{equation*}
    \hQ=\ket{+}_1\ket{+}_2\otimes\spn\{\ket{\Phi^+}_{34},\ket{\Psi^+}_{34}\}.
  \end{equation*}
  On $\hQ$, the gate $Z(f)U$ acts as the identity, because $\RX(\pm\vartheta)\ket{+}=\ket{+}$ and $\RX(\vartheta')\otimes\RX(-\vartheta')$ acts as the identity on $\spn\{\ket{\Phi^+},\ket{\Psi^+}\}$. Hence $D:=I_{16}$ satisfies $D\doteq Z(f)U$ on $\hQ$, and Lemma~\ref{lem:enlarge}(b) yields $D\doteq Z(f)U$ on $\Q$.
  \item Since $Z(f)^2=I_{16}$, the gate $Z(f)D=Z\otimes Z\otimes I_2\otimes I_2$ satisfies $Z(f)D\doteq U$ on $\Q$. It realizes the logical Pauli-$Z$ gate, in agreement with Theorem~\ref{thm:pauli}, since no tensor factor of $U$ is diagonal or anti-diagonal.
\end{itemize}
\end{example}

\section{Transversal Physical Dyadic \texorpdfstring{$Z$}{Z}-Rotations Suffice to Realize Logical Diagonal Gates in CSS Codes When \texorpdfstring{$d_Z\ge 2$}{dZ >= 2}}\label{sec:dyadic}

In this section, we prove Theorem~\ref{thm:dyadic} and Corollary~\ref{cor:dyadic}, which strengthen Theorem~\ref{thm:main} when $d_Z \ge 2$: not only do transversal physical $Z$-rotations suffice to realize transversally realizable logical diagonal gates in CSS codes, they can in fact be chosen to be transversal physical dyadic $Z$-rotations.

Throughout, $\Q=\CSS{C_1}{C_2}$ is a CSS code of length $n$ with $k_1=\dim(C_1)$ and $k_2=\dim(C_2)$, and $D_\theta$ denotes the transversal physical $Z$-rotation with angle vector $\theta\in\RR^n$ (Definition~\ref{def:transversal}). Recall that $D_\theta\ket{v}=\expi{\theta\cdot v}\ket{v}$ for every $v\in\F^n$, where $\theta\cdot v\in\RR$ is evaluated over the reals.

We begin by characterizing when a transversal physical $Z$-rotation $D_\theta$ preserves $\Q$; the proof is given in Appendix~\ref{app:criterion}.
\begin{lemma}\label{lem:criterion}
The transversal physical $Z$-rotation $D_\theta$ preserves $\Q$ if and only if
\begin{equation}\label{eq:criterion}
  \theta\cdot(u\oplus x)-\theta\cdot u\in2\pi\ZZ\qquad\text{for all }u\in C_1\text{ and }x\in C_2.
\end{equation}
In this case, $D_\theta\ket{u+C_2}=\expi{\theta\cdot u}\ket{u+C_2}$ for every $u\in C_1$, so $D_\theta$ realizes a logical diagonal gate on $\Q$.
\end{lemma}

We first prove Theorem~\ref{thm:dyadic} in the case where $k\ge1$ and $d(C_1^\perp) \ge 3$. The condition on dual distance is equivalent to requiring that in any generator matrix of $C_1$, all columns are distinct and non-zero. In other words, no coordinate is identically zero in $C_1$, and no two distinct coordinates agree on every $u\in C_1$. The case $k=0$ is already handled in Remark~\ref{rem:kzero}, and we resolve the remaining elementary case $d(C_1^\perp) \le 2$ after presenting this main argument.

We use the following standard fact: if $A\subseteq\F^n$ is a linear code and $\phi\colon A\to\F$ is a linear map, then $\sum_{a\in A}(-1)^{\phi(a)}$ equals $|A|$ if $\phi=0$ and equals $0$ otherwise, since a nonzero $\phi$ takes each of the values $0$ and $1$ on exactly half of $A$.
In particular, if $d_Z\ge2$ and coordinate $j\in[n]$ is not identically zero in $C_1$, then it is not identically zero in $C_2$ either (otherwise, $e_j\in C_2^\perp\setminus C_1^\perp$, which implies $d_Z=1$), and hence $\sum_{x\in C_2}(-1)^{x(j)}=0$.

\begin{proof}[Proof of Theorem~\ref{thm:dyadic} when $d(C_1^\perp) \ge 3$]
Since the columns of a generator matrix of $C_1$ are nonzero and distinct, the observation above gives $\sum_{x\in C_2}(-1)^{x(j)}=0$ for every $j\in[n]$.

Fix $j\in[n]$. Since the columns are nonzero and distinct, the linear maps $u\mapsto u(j)$ and, for $i\neq j$, $u\mapsto u(i)\oplus u(j)$ are nonzero on $C_1$. Writing $u(i)=\frac12\bigl(1-(-1)^{u(i)}\bigr)$ and using the standard fact above, we obtain, for every $i\in[n]$,
\begin{align*}
  \sum_{u\in C_1}(-1)^{u(j)}u(i)&=\frac12\sum_{u\in C_1}(-1)^{u(j)}-\frac12\sum_{u\in C_1}(-1)^{u(i)\oplus u(j)}\\
  &=-2^{k_1-1}\ind{i=j}.
\end{align*}
Multiplying by $\theta(i)$ and summing over $i\in[n]$ yields
\begin{equation}\label{eq:inversion}
  \theta(j)=-\frac{1}{2^{k_1-1}}\sum_{u\in C_1}(-1)^{u(j)}\,\theta\cdot u.
\end{equation}
Now write each $u\in C_1$ uniquely as $u=y\oplus x$ with $y\in C_1/C_2$ and $x\in C_2$. By Lemma~\ref{lem:criterion}, $\theta\cdot(y\oplus x)=\theta\cdot y+2\pi m_{y,x}$ for some $m_{y,x}\in\ZZ$. Since $(-1)^{u(j)}=(-1)^{y(j)+x(j)}$ and $\sum_{x\in C_2}(-1)^{x(j)}=0$, the terms involving $\theta\cdot y$ cancel:
\begin{align*}
  &\sum_{u\in C_1}(-1)^{u(j)}\,\theta\cdot u\\
  &= \sum_{y\in C_1/C_2} (-1)^{y(j)}(\theta\cdot y)\sum_{x\in C_2}(-1)^{x(j)} \\
  &\qquad + 2\pi\sum_{y\in C_1/C_2}\sum_{x\in C_2}(-1)^{y(j)+x(j)}m_{y,x}\\
  &= 2\pi\sum_{y\in C_1/C_2}\sum_{x\in C_2}(-1)^{y(j)+x(j)}m_{y,x}\in2\pi\ZZ.
\end{align*}
By~\eqref{eq:inversion}, $\theta(j)\in\frac{2\pi}{2^{k_1-1}}\ZZ=\frac{\pi}{2^{p}}\ZZ$. As $j\in[n]$ was arbitrary, $\theta\in\frac{\pi}{2^{p}}\ZZ^n$. This proves the second statement of Theorem~\ref{thm:dyadic}, and the first statement holds with $\theta':=\theta$.
\end{proof}


We are now left with the case when $1 \le d(C_1^\perp) \le 2$. 

\begin{proof}[Proof of Theorem~\ref{thm:dyadic} when $1 \le d(C_1^\perp) \le 2$] Now, $C_1$ either has an identically zero coordinate or two distinct coordinates that agree on all $u\in C_1$. Note that, in this case, only the first statement of Theorem~\ref{thm:dyadic} needs to be proved, and $\theta$ itself need not be dyadic. Indeed, $D_\theta$ acts on the coset states only via the phases $\expi{\theta\cdot u}$ ($u\in C_1$). Angles on identically zero coordinates are therefore irrelevant, and angles on any set $K$ of coordinates that agree on $C_1$ matter only through their sum $\theta_K:=\sum_{i\in K}\theta(i)$; for instance, $\RZ(\vartheta)\otimes\RZ(-\vartheta)$ applied to two such coordinates acts as the identity on $\Q$ for any $\vartheta\in\RR$. 

Partition the coordinates not identically zero in $C_1$ into maximal sets $K$ of coordinates that agree on $C_1$, choose one $r_K\in K$ per set, and put $R:=\{r_K\}$ (nonempty since $k_1\ge k\ge1$). Define $\theta'\in\RR^n$ by $\theta'(r_K):=\theta_K$ for each $K$ and $\theta'(i):=0$ for $i\notin R$. Since every $u\in C_1$ satisfies $u(i)=u(r_K)$ for $i\in K$ and $u(i)=0$ for every coordinate $i$ that is identically zero in $C_1$,
\begin{equation}\label{eq:merge}
  \theta\cdot u=\theta'\cdot u=\theta'_R\cdot u_R\qquad\text{for all }u\in C_1.
\end{equation}
By the first equality, $D_{\theta'}\psi=D_\theta\psi$ for all $\psi\in\Q$.

To prove $\theta'\in\frac{\pi}{2^p}\ZZ^n$, it suffices to show $\theta'_R\in\frac{\pi}{2^p}\ZZ^{|R|}$. Puncture to $R$ and set $\widetilde C_i:=\{u_R:u\in C_i\}$ ($i=1,2$). By construction of $R$, the linear map $u\mapsto u_R$ is injective on $C_1$ (hence on $C_2\subseteq C_1$), so $\dim(\widetilde C_i)=k_i$, and any generator matrix of $\widetilde C_1$ has nonzero, distinct columns; thus, $d(\widetilde{C}_1^\perp) \ge 3$.  Then, $\widetilde\Q:=\CSS{\widetilde C_1}{\widetilde C_2}$ encodes $k\ge1$ logical qubits and has $d_Z(\widetilde\Q)\ge2$, since any $r\in R$ vanishing on $\widetilde C_2$ would give $e_r\in C_2^\perp\setminus C_1^\perp$, contradicting $d_Z\ge2$. By~\eqref{eq:merge} and Lemma~\ref{lem:criterion}, $D_{\theta'_R}$ preserves $\widetilde\Q$. Applying the case already proved (dual distance at least $3$) to $\widetilde\Q$ yields $\theta'_R\in\frac{\pi}{2^p}\ZZ^{|R|}$, and hence $\theta'\in\frac{\pi}{2^p}\ZZ^n$.
\end{proof}

\medskip

\begin{proof}[Proof of Corollary~\ref{cor:dyadic}]
Let $U$ be a transversal physical gate that realizes a logical diagonal gate $U_L$ on $\Q$. By Theorem~\ref{thm:main}, there exists $\theta\in\RR^n$ such that $D_\theta\doteq U$ on $\Q$. Theorem~\ref{thm:dyadic} then yields $\theta'\in\frac{\pi}{2^{k_1-2}}\ZZ^n$ with $D_{\theta'}\psi=D_\theta\psi$ for all $\psi\in\Q$. Hence $D_{\theta'}\doteq U$ on $\Q$, so $D_{\theta'}$ realizes $U_L$ on $\Q$.
\end{proof}

\medskip

\begin{remark}\label{rem:phases}
If $d_Z\ge2$ and $D_\theta$ preserves $\Q$, then the logical diagonal gate $\diag\bigl(\expi{\theta\cdot y}:y\in C_1/C_2\bigr)$ realized by $D_\theta$ (Lemma~\ref{lem:criterion}) has $2^{k_2}$-th roots of unity on its diagonal, with entry~$1$ on $\ket{\mathbf{0}_n+C_2}$, even when $\theta$ is not dyadic. Indeed, since $d_Z\ge2$, each coordinate is either identically zero in $C_1$ or equal to~$1$ on exactly half of each coset of $C_2$ in $C_1$, giving $\sum_{v\in y+C_2}\theta\cdot v=\sum_{x\in C_2}\theta\cdot x$ for all $y\in C_1/C_2$. 
By~\eqref{eq:criterion}, the left- and right-hand sides are congruent modulo~$2\pi$ to $|C_2|\,(\theta\cdot y)$ (with $u=y$) and~$0$ (with $u=\mathbf{0}_n$), respectively, so $\theta\cdot y\in\frac{2\pi}{2^{k_2}}\ZZ=\frac{\pi}{2^{k_2-1}}\ZZ$. Consequently, whenever this logical gate is nontrivial, it has the form studied in~\cite[Theorem~5]{RK26b}: its diagonal entries are $\expi{\frac{\pi}{2^m}\phi(y)}$ ($y\in C_1/C_2$), where $0\le m\le k_2-1$ is an integer and $\phi\colon C_1/C_2\to\ZZ$ satisfies $\phi(\mathbf{0}_n)=0$ and takes at least one odd value.

By~\cite[Remark~5]{RK26b} (see also~\cite{CLMRS26}), any such logical diagonal gate decomposes into a product of logical single-qubit and multi-controlled $Z$-rotations with dyadic angles, though these factors need not themselves be transversally realizable on the same code. Thus, on a CSS code with $d_Z\ge2$, the only logical diagonal gates realizable via transversal physical $Z$-rotations are such products. Moreover, via the appending framework of~\cite{RK26b}, one can construct CSS codes with nontrivial parameters ($k\ge1$ and $d\ge3$) on which transversal physical $Z$-rotations realize any prescribed finite set of addressable logical single-qubit and multi-controlled $Z$-rotations with dyadic angles, and hence any product of them.
\end{remark}

We conclude this section with two examples: Example~\ref{ex:rep} shows that the hypothesis $d_Z \ge 2$ cannot be dropped, while Example~\ref{ex:nondyadic} illustrates that a transversal physical $Z$-rotation $D_\theta$ preserving $\Q$ need not itself have dyadic angles, highlighting why Theorem~\ref{thm:dyadic} must in general pass from $\theta$ to a dyadic angle vector $\theta'$.

\begin{example}[The assumption $d_Z \ge 2$ cannot be dropped]\label{ex:rep}
If $e_j\in C_2^\perp\setminus C_1^\perp$ for some $j\in[n]$ (so $d_Z=1$), then Lemma~\ref{lem:criterion} implies that $\RZ(\vartheta)$ on qubit $j$ preserves $\Q$ for every $\vartheta\in\RR$ and realizes $\ket{y+C_2}\mapsto\expi{\vartheta y(j)}\ket{y+C_2}$. For instance, on the bit-flip repetition code ($C_2=\{000\}$, $C_1=\{000,111\}$), this logical gate is $\diag(1,\expi{\vartheta})$. By contrast, every dyadic $D_{\theta'}$ preserves $\Q$ and realizes $\diag(1,\expi{\theta'\cdot111})$, where $\expi{\theta'\cdot111}$ is a root of unity whose order is a power of~$2$. For $\vartheta=1$, since $\expi{1}$ is not a root of unity, no dyadic $D_{\theta'}$ realizes $\diag(1,\expi{1})$, so the conclusions of Theorem~\ref{thm:dyadic} and Corollary~\ref{cor:dyadic} fail without $d_Z\ge2$.
\end{example}

\begin{example}[The angles of a realization need not be dyadic]\label{ex:nondyadic}
Consider the $[[21,1,3]]$ CSS code $\Q = \CSS{C_1}{C_2}$ obtained by concatenating the $[[7,1,3]]$ Steane code with the $3$-qubit bit-flip repetition code ($\ket{0} \mapsto \ket{000}$ and $\ket{1} \mapsto \ket{111}$), so that $C_1$ and $C_2$ are obtained by repeating each coordinate of the $[7,4]$ Hamming code and its $[7,3]$ even-weight subcode three times, respectively; here $k_1=4$ and $d_Z = 3 \ge 2$. Although $\RZ(\frac{\pi}{6})$ is not a dyadic $Z$-rotation, the transversal physical $Z$-rotation $D_\theta = \RZ(\frac{\pi}{6})^{\otimes 21}$ preserves $\Q$ and realizes the logical phase gate $\diag(1, -\iota)$. Indeed, if $u \in C_1$ is obtained by triplicating a Hamming codeword $\bar{u}$ of weight $w = \wH(\bar{u})$, then $\theta \cdot u = \frac{\pi}{6}\wH(u) = \frac{\pi}{2}w$. Since $w \in \{0, 4\}$ when $u \in C_2$ and $w \in \{3, 7\}$ when $u \in C_1 \setminus C_2$, we have $\theta \cdot u \in 2\pi\ZZ$ for all $u \in C_2$ and $\theta \cdot u \in -\frac{\pi}{2} + 2\pi\ZZ$ for all $u \in C_1 \setminus C_2$; Lemma~\ref{lem:criterion} therefore implies that $D_\theta$ preserves $\Q$ and realizes $S^\dag = \diag(1, \exp\{-\iota\pi/2\}) = \diag(1, -\iota)$. Here the maximal sets of coordinates that agree on $C_1$ are the seven blocks $K$ of three repeated coordinates, and $\theta_K = 3 \cdot \frac{\pi}{6} = \frac{\pi}{2} \in \frac{\pi}{2^2}\ZZ$ for each block, in accordance with Theorem~\ref{thm:dyadic} for $p = k_1 - 2 = 2$. Thus, the vector $\theta'$ of Theorem~\ref{thm:dyadic} applies $\RZ(\frac{\pi}{2})$ to one chosen qubit in each block and $I_2$ to the remaining $14$ qubits, realizing the same logical gate via a transversal physical dyadic $Z$-rotation.
\end{example}

\section{Conclusion}\label{sec:conclusion}
In this paper, we showed that on any CSS code, every logical gate diagonal in the coset-state basis that can be realized by a transversal physical gate can also be realized by a transversal physical $Z$-rotation on the same code. Moreover, every tensor factor in the original transversal physical gate that is neither diagonal nor anti-diagonal can be replaced by $I_2$ or $Z$; in particular, if no factor is diagonal or anti-diagonal, the transversal physical gate realizes a logical $Z$-type Pauli gate. We further showed that when the $Z$-distance is at least~$2$, the angles of the realizing transversal physical $Z$-rotation can be chosen to be dyadic, even though a starting transversal physical $Z$-rotation need not have dyadic angles.

Consequently, whenever $d_Z \ge 2$, the transversal physical dyadic $Z$-rotations $U(p,w)$ studied in~\cite{RK26b} capture every logical diagonal gate realizable on a CSS code by an arbitrary transversal physical gate. Combining this characterization with~\cite[Remark~5]{RK26b} (see also~\cite{CLMRS26}) yields an equivalence. On the one hand, every logical diagonal gate that is transversally realizable on a CSS code with $d_Z \ge 2$ decomposes as a product of logical single-qubit and multi-controlled $Z$-rotations with dyadic angles (although these factors need not themselves be transversally realizable on the same code). On the other hand, the appending framework of~\cite{RK26b} constructs CSS codes with $d \ge 3$ implementing any prescribed product of such gates (Remark~\ref{rem:phases}).

We conclude with several directions for future work. First, it remains open whether Theorems~\ref{thm:main} and~\ref{thm:dyadic} extend beyond binary CSS codes to general stabilizer codes or to qudit CSS codes; see~\cite{KE26,HZHZ26} for related progress beyond CSS codes. Second, our analysis focuses on transversal physical gates that are tensor products of single-qubit gates acting within a single code block; extending these arguments to multi-block transversal gates or to fold-transversal gates is a natural next step. Third, we restrict attention to transversal physical gates that realize logical gates diagonal in the coset-state basis, leaving open the characterization of transversal realizations of non-diagonal logical gates such as the logical Hadamard gate. Finally, the exponent $p = k_1 - 2$ in Theorem~\ref{thm:dyadic} is not tight in general: for the Steane code, Theorem~\ref{thm:dyadic} gives $p = 2$ (angles in $\frac{\pi}{4}\ZZ$), whereas every transversal physical $Z$-rotation preserving the code has angles in $\frac{\pi}{2}\ZZ$ (i.e., $p = 1$). Determining the smallest sufficient $p$ from the structure (e.g., divisibility properties) of $C_1$ and $C_2$ is an interesting problem.

\section*{Acknowledgment}
The main results of this manuscript were initially conceived by the authors. The authors used Claude Opus 5.5 (Anthropic) to assist in developing the proofs of Theorems~\ref{thm:main} and~\ref{thm:dyadic} (Sections~\ref{sec:proof} and~\ref{sec:dyadic}), including the main induction argument for Theorem~\ref{thm:main}. Claude Opus 5.5 also assisted with the literature review. In addition, Claude Opus 5.5, GPT Astra (OpenAI), Gemini 4 Hydrogen (Google), and Gemini Helium (Google) were used to edit and polish the text. The authors independently verified all derivations and references and take full responsibility for the correctness of the arguments and claims in this manuscript.




\clearpage

\appendices 

\section{Proof of Lemma~\ref{lem:stabstate}}\label{app:stabstate}
\begin{proof}
Define the $n$-qubit operators
\begin{equation*}
  \Pi_X := \frac{1}{|C_2|}\sum_{x\in C_2} X(x), \quad
  \Pi^y_Z := \frac{1}{|C_2^\perp|}\sum_{f\in C_2^\perp} (-1)^{f\cdot y}\, Z(f).
\end{equation*}
For every $v\in\F^n$, we have 
\begin{equation*}
    \Pi^y_Z\ket{v}=\Biggl(\frac{1}{\lvert C_2^\perp\rvert}\sum_{f\in C_2^\perp}(-1)^{f\cdot(y\oplus v)}\Biggr)\ket{v},
\end{equation*}
where the scalar equals $1$ if $y\oplus v\in(C_2^\perp)^\perp=C_2$ (i.e., $v \in y+C_2$) and $0$ otherwise; hence, $\Pi^y_Z=\sum_{v\in y+C_2}\proj{v}$. Moreover, 
\begin{equation*}
    \Pi_X\ket{v}=\frac{1}{\sqrt{\lvert C_2\rvert}}\ket{y+C_2} \text{ for every } v\in y+C_2.
\end{equation*}
Therefore,
\begin{equation*}
  \Pi_X\Pi^y_Z=\frac{1}{\sqrt{|C_2|}}\sum_{v\in y+C_2}\ket{y+C_2}\bra{v}=\proj{y+C_2},
\end{equation*}
and expanding the product $\Pi_X\Pi^y_Z$ using $|C_2|\,|C_2^\perp|=2^n$ gives~\eqref{eq:projector}.

To prove~\eqref{eq:reducedstate}, let $\omega^c:=[n]\setminus\omega$. Up to tensor reordering, $X(x)Z(f)=X(x_\omega)Z(f_\omega)\otimes X(x_{\omega^c})Z(f_{\omega^c})$, so
\begin{equation*}
\Tr_{\omega^c}\bigl(X(x)Z(f)\bigr)=\Tr\bigl(X(x_{\omega^c})Z(f_{\omega^c})\bigr)\,X(x_\omega)Z(f_\omega).
\end{equation*}
The trace on the right equals $2^{|\omega^c|}$ if $x_{\omega^c}$ and $f_{\omega^c}$ are both zero, and $0$ otherwise; for $x\in C_2$ and $f\in C_2^\perp$, this holds if and only if $x\in C_2[\omega]$ and $f\in C_2^\perp[\omega]$. Applying $\Tr_{\omega^c}$ to~\eqref{eq:projector} and using $2^{|\omega^c|}/2^n=2^{-|\omega|}$ gives~\eqref{eq:reducedstate}.

Finally, suppose $U\ket{y+C_2}=c\ket{y+C_2}$ for some $c\in\CC$. Since $U$ is unitary, $|c|=1$, and hence $U\proj{y+C_2}U^\dagger=\proj{y+C_2}$. Writing $U=U_\omega\otimes U_{\omega^c}$ up to tensor reordering, we get
\begin{align*}
  \rho^y_\omega
  &= \Tr_{\omega^c}\bigl(U\proj{y+C_2}U^\dagger\bigr) \\
  &= U_\omega\,\Tr_{\omega^c}\bigl(\proj{y+C_2}\bigr)\,U_\omega^\dagger
  = U_\omega\rho^y_\omega U_\omega^\dagger,
\end{align*}
where the second equality follows from linearity of the partial trace and cyclicity of the trace on~$\omega^c$ (since $U_{\omega^c}$ is unitary).
\end{proof}

\section{Proof of Lemma~\ref{lem:criterion}}\label{app:criterion}
\begin{proof}
For any $u\in C_1$, applying $D_\theta$ to $\ket{u+C_2}=\frac{1}{\sqrt{|C_2|}}\sum_{x\in C_2}\ket{u\oplus x}$ gives
\begin{equation*}
  D_\theta\ket{u+C_2}
  = \frac{1}{\sqrt{|C_2|}}\sum_{x\in C_2}\expi{\theta\cdot(u\oplus x)}\ket{u\oplus x}.
\end{equation*}

Suppose first that $D_\theta$ preserves $\Q$, and fix $u\in C_1$. Then $D_\theta\ket{u+C_2}\in\Q$ is supported on the coset $u+C_2$. Since the coset states form a basis of $\Q$ and have pairwise disjoint supports, they are pairwise orthogonal, and every coset state $\ket{v+C_2}$ with $v+C_2\neq u+C_2$ is also orthogonal to $D_\theta\ket{u+C_2}$. Expanding $D_\theta\ket{u+C_2}$ in this orthogonal basis therefore gives $D_\theta\ket{u+C_2}=\alpha\ket{u+C_2}$ for some $\alpha\in\CC$. Comparing coefficients of the computational basis states $\ket{u\oplus x}$ ($x\in C_2$) gives $\expi{\theta\cdot(u\oplus x)}=\alpha$ for all $x\in C_2$. Taking $x=\mathbf{0}_n$ yields $\alpha=\expi{\theta\cdot u}$. Hence $\expi{\theta\cdot(u\oplus x)}=\expi{\theta\cdot u}$, so $\theta\cdot(u\oplus x)-\theta\cdot u\in2\pi\ZZ$ for all $x\in C_2$. Since $u\in C_1$ was arbitrary, this establishes~\eqref{eq:criterion}.

Conversely, if~\eqref{eq:criterion} holds, then $\expi{\theta\cdot(u\oplus x)}=\expi{\theta\cdot u}$ for all $u\in C_1$ and $x\in C_2$. The formula above then reduces to $D_\theta\ket{u+C_2}=\expi{\theta\cdot u}\ket{u+C_2}$ for every $u\in C_1$. Since the coset states form a basis of $\Q$, the gate $D_\theta$ preserves $\Q$ and realizes a logical diagonal gate on $\Q$.
\end{proof}

\end{document}